\documentclass[journal]{IEEEtran}
\usepackage{xcolor,soul,framed} 
\usepackage{graphicx}
\usepackage{float}
\usepackage{graphicx}
\usepackage{adjustbox}
\usepackage{color}
\usepackage{algorithm}
\usepackage{algorithmic}
\usepackage{amsfonts}
\usepackage{mathtools}
\usepackage{tabularx}
\usepackage{subcaption}
\colorlet{shadecolor}{yellow}

\usepackage{array}
\usepackage{amsmath}

\usepackage{mdwmath}
\usepackage{mdwtab}
\usepackage{eqparbox}
\usepackage{url}
\usepackage{tcolorbox}

\usepackage{booktabs}

\begin{document}
    \title{A Collaborative Thing-Edge-Cloud Architecture for the Agentic AI-Enabled Metaverse}
\author{Zijian Long, Haiwei Dong,~\IEEEmembership{Senior Member,~IEEE}, and Abdulmotaleb El Saddik,~\IEEEmembership{Fellow,~IEEE}
\thanks{Zijian Long and Abdulmotaleb El Saddik are with the School of Electrical Engineering and Computer Science, University of Ottawa, Ottawa, ON K1N 6N5, Canada (e-mail: \{zlong038,  elsaddik\}@uottawa.ca).}
\thanks{Haiwei Dong is with the University of Ottawa, Ottawa, ON K1N 6N5, Canada and Dayan Technologies Co., Ltd., Jiaxing, China. (e-mail: haiwei.dong@ieee.org).}\\
\thanks{Corresponding author: Haiwei Dong.}
\thanks{Copyright (c) 20xx IEEE. Personal use of this material is permitted. However, permission to use this material for any other purposes must be obtained from the IEEE by sending a request to pubs-permissions@ieee.org.}}
\markboth{IEEE Internet of Things Journal}%
{Shell \MakeLowercase{\textit{et al.}}: A Sample Article Using IEEEtran.cls for IEEE Journals}


\maketitle


\maketitle


\begin{abstract}
The integration of agentic AI into the metaverse enables the transformation of static virtual environments into persistent and autonomous systems endowed with continuous perception and adaptive decision-making. This paper proposes a unified thing-edge-cloud architecture for agentic metaverse deployment that coordinates heterogeneous learning-based agents and multimodal large language model (MLLM)-based agents across system layers. At the edge layer, a multi-agent deep reinforcement learning (MADRL)-based adaptive bandwidth allocation strategy is developed to optimize streaming performance under dynamic network conditions, achieving at least a 14\% improvement in user quality of experience (QoE) over representative streaming baselines. At the cloud layer, we introduce a metaverse-oriented benchmarking framework for evaluating the scene understanding capabilities of MLLMs. Fourteen representative MLLMs are systematically benchmarked through pairwise comparisons using an MLLM-as-a-judge paradigm with metaverse-specific semantic criteria. Human expert validation shows that the MLLM judge achieves an agreement rate of 87.6\% with expert consensus. Removing the metaverse-specific criteria reduces the agreement rate to 78.9\%, demonstrating the effectiveness and importance of the proposed benchmark design.

\end{abstract}


\IEEEpeerreviewmaketitle

\section{Introduction} \label{introduction}

An AI agent is typically defined as a goal-oriented system that can perceive its environment, maintain context, invoke tools, and adapt its actions over time \cite{acharya2025agentic}. This represents a shift from static, prompt-driven models toward interactive and adaptive systems. Recent advances in multimodal large language models (MLLMs) have substantially strengthened AI agents by enabling unified reasoning over text, images, and other modalities. MLLM-based agents demonstrate strong capabilities in vision-language grounding, multimodal reasoning, and tool-assisted decision-making. However, as tasks become more open-ended and long-term, single-agent systems increasingly struggle to maintain coherence, scalability, and reliability. Agentic AI has emerged to address these limitations by emphasizing structured reasoning, task decomposition, long-horizon planning, and sequential action execution with minimal human intervention \cite{sapkota2026ai}. Rather than focusing on isolated intelligence, agentic AI centers on coordinated multi-agent systems in which specialized agents share context, collaborate in reasoning, and execute interdependent actions. This coordinated paradigm enables agentic AI systems to tackle complex, evolving problems that exceed the cognitive and operational capacity of individual agents.

The metaverse has emerged as a paradigm for next-generation digital environments characterized by persistence, interoperability, and embodied interaction, where users interact with digital assets and entities in real time \cite{wang2022survey}. Its development is driven by the convergence of multiple enabling technologies, including extended reality (XR) for immersive interaction, large-scale 3D simulation engines for realistic world modeling, distributed cloud-edge computing for scalable execution, high-bandwidth communication networks for low-latency synchronization, and blockchain technologies for decentralized asset ownership and trust management \cite{qin2024metaeconomics}. These technologies support continuous rendering, synchronous interaction, and the ongoing evolution of virtual environments. Within this paradigm, a functional metaverse supports rich environmental perception, coherent behavior across heterogeneous entities, adaptive responses to user actions, and large-scale concurrent interaction.

However, most existing metaverse platforms remain constrained by limited autonomy and restricted computational and network resources \cite{long2023human}. Virtual objects and agents are typically controlled by pre-scripted logic, which significantly limits their capacity to perceive contextual cues and adapt to dynamic environments. Content generation and environmental updates are largely manual or template-driven, offering minimal support for continuous and autonomous evolution. Moreover, current infrastructures struggle to allocate computational and communication resources efficiently under heterogeneous and rapidly changing interaction demands. Consequently, while many systems achieve impressive visual fidelity, they fail to provide the adaptability, scalability, and sustained responsiveness necessary for intelligent and evolving virtual environments.

The integration of agentic AI into metaverse systems offers a promising pathway to address existing limitations by enabling autonomous, goal-directed behavior through the coordination of multiple agents. Such capabilities are critical for enhancing user quality of experience (QoE) in dynamic and interactive metaverse environments. Nevertheless, several key challenges continue to impede the realization of fully agentic metaverse systems:

\begin{itemize}

\item Designing a unified architecture is intrinsically difficult due to the heterogeneity of agent roles and requirements. Agents responsible for high-level reasoning, perception, control, and real-time interaction differ substantially in their latency sensitivity, computational demands, and optimal deployment locations. Determining how to place these agents across thing, edge, and cloud layers, while ensuring efficient coordination and information sharing under dynamic conditions, remains a complex system-level problem. Existing solutions often rely on task-specific designs, thereby limiting cross-agent collaboration, closed-loop adaptation, and overall system coherence.

\item Real-time resource management remains inadequate for agents operating in highly dynamic environments. Although edge computing helps reduce latency, most current resource allocation strategies are based on static heuristics or fixed policies that do not respond effectively to variations in user behavior, network conditions, or scene complexity. This rigidity hinders efficient bandwidth allocation and makes it difficult to maintain stable and high QoE as interaction patterns evolve.

\item Rigorous evaluation frameworks for assessing the cognitive competence of MLLMs in metaverse contexts are still lacking. Existing benchmarks predominantly focus on closed-ended or answer-matching tasks and fail to capture the open-ended, context-dependent understanding required for agentic decision-making. It remains unclear whether current MLLMs can reliably provide the global cognitive support necessary for agentic metaverse systems.

\end{itemize}

To address these challenges, this paper makes three principal contributions. First, we propose a novel thing-edge-cloud architecture that structurally decouples high-level cognitive reasoning from low-level real-time execution. Unlike traditional centralized architectures, this design strategically deploys MLLM-based agents in the cloud for complex semantic reasoning and lightweight agents at the edge for latency-sensitive control. This hierarchical coordination enables the system to simultaneously satisfy the conflicting requirements of deep cognitive understanding and millisecond-level responsiveness. Second, we introduce a multi-agent deep reinforcement learning (MADRL) mechanism for dynamic bandwidth allocation. In contrast to conventional single-agent reinforcement learning and heuristic-based approaches that optimize resource allocation for each user independently and often lead to resource contention, our approach models edge agents as cooperative decision-makers. By learning coordinated policies under the centralized training with decentralized execution (CTDE) paradigm, we significantly enhance QoE in resource-constrained multi-user environments. Third, to the best of our knowledge, we propose the first metaverse-oriented benchmarking framework for assessing the scene understanding capabilities of MLLMs. Departing from generic vision-language benchmarks that focus on closed-ended tasks, we construct a rubric-driven ``MLLM-as-a-judge'' evaluation pipeline with explicit metaverse-specific semantic criteria. This provides a rigorous method to quantify the reliability of MLLMs in interpreting open-ended, dynamic 3D virtual environments.

The remainder of this paper is organized as follows. Section~\ref{related} reviews the relevant literature. Section~\ref{framework} describes the proposed thing-edge-cloud architecture and its core components. Section~\ref{method} details the MADRL-based adaptive edge resource allocation strategy. Section~\ref{case} reports a case study that integrates adaptive resource allocation with scene understanding in an agentic metaverse environment. Finally, Section~\ref{conclusion} concludes the paper and discusses future research directions.

\section{Related Work} \label{related}

\subsection{Evolution of Metaverse Platforms}

Metaverse platforms have evolved through three representative stages. Early metaverse platforms emerged in the form of browser-based or desktop-accessible virtual worlds, exemplified by Second Life and Roblox \cite{zhou2011individual, mancuso2023microfoundation}. These systems relied primarily on centralized cloud servers for world simulation and state management, while clients rendered relatively lightweight graphics locally. Interaction was largely asynchronous or loosely synchronized, and system intelligence was minimal, with virtual objects and avatars governed by scripted logic. This stage emphasized persistence and social presence but offered limited immersion and responsiveness.

The second stage was driven by the rise of social XR platforms and immersive multiplayer experiences, such as VRChat and Rec Room \cite{han2022virtual}. These systems shifted toward high-fidelity local rendering on XR headsets or PCs, significantly improving immersion and embodiment. Cloud servers mainly provided centralized world-state management, user identity and session persistence, and backend service support, while most rendering and interaction logic executed on user devices. Although visual realism and real-time interaction improved, performance became tightly coupled to local hardware capabilities, and scalability remained constrained.

More recent platforms have entered a third stage characterized by the adoption of edge computing to support low-latency, large-scale interactive environments \cite{van2022edge}. By offloading rendering, streaming, and computationally intensive tasks to edge servers closer to users, cloud-rendered XR systems and large-scale virtual environments can provide more consistent performance across heterogeneous devices \cite{long2022interacting}. This shift reduces end-to-end latency, supports higher concurrency, and lays the groundwork for more adaptive and intelligent metaverse services.

\subsection{Real-Time Network Resource Allocation}

Real-time network resource allocation has progressed from static, rule-based mechanisms toward adaptive and learning-driven approaches. Traditional methods relied on predefined quality of service (QoS) policies and congestion control protocols, which were effective for conventional video streaming and web traffic but insufficient in highly dynamic environments. The emergence of adaptive streaming techniques such as Dynamic Adaptive Streaming over HTTP (DASH) and HTTP Live Streaming (HLS) enabled bitrate selection to respond to variations in throughput and buffer conditions, improving delivery stability \cite{bin2021new}. Hybrid strategies that combined bandwidth estimation, buffer occupancy, and client-side heuristics further enhanced performance. Nevertheless, these approaches remained limited in handling rapid network fluctuations and competition among multiple users. More recent research has adopted reinforcement learning (RL) to support predictive and fine-grained resource control, leveraging network states, historical performance, and QoE-related metrics to guide decision-making \cite{xiao2019deepvr}. While single-agent RL has been widely used for adaptive bitrate selection, multi-agent RL introduces coordinated learning among multiple decision-makers, offering advantages in modeling shared-resource competition, improving adaptability, and enhancing overall system efficiency \cite{li2023toward}.

\subsection{Visual Scene Understanding}

Visual scene understanding refers to an intelligent system’s ability to perceive visual inputs and infer high-level semantics concerning objects, spatial relationships, and overall contextual structure. Early work focused on task-specific computer vision models for image classification, object detection, and semantic segmentation, with convolutional architectures such as ResNet and later transformer-based architectures such as Vision Transformer and DETR achieving strong performance on static visual recognition tasks \cite{yuan2021tokens}. Subsequent advances in multimodal learning shifted the field toward more expressive and flexible representations by integrating visual encoders with LLMs. This integration has also enabled vision-language reasoning for tasks including open-ended image captioning, visual question answering, and spatial inference. Recent research has further extended these capabilities to dynamic and embodied settings by incorporating temporal information and three-dimensional structure. For instance, Video-3D LLM leverages position-aware video representations to enhance 3D scene reasoning, while MetaVQA introduces an embodied evaluation framework that emphasizes spatial relations and multi-frame context \cite{zheng2025video, wang2025embodied}. Collectively, these developments mark a transition from isolated visual recognition toward holistic multimodal scene understanding grounded in the integration of visual perception and language-based reasoning.

Benchmarking the open-ended scene understanding capabilities of MLLMs has become an increasingly important yet challenging problem. Traditional automatic evaluation metrics, such as n-gram overlap or fixed-answer accuracy, are poorly suited to free-form vision-language outputs because they fail to reflect semantic correctness, relational coherence, and overall descriptive quality. To overcome these limitations, recent work has introduced the MLLM-as-a-judge paradigm, in which MLLMs are used as evaluators of multimodal outputs \cite{chen2024mllm}. By exploiting their advanced reasoning and language understanding abilities, MLLM judges can perform comparative or pairwise assessments that focus on holistic semantic fidelity rather than surface-level token matching. Empirical studies suggest that this paradigm provides more robust, interpretable, and flexible evaluations, particularly for complex scene descriptions and multimodal reasoning tasks where multiple valid responses may exist.

Despite substantial progress across individual research threads, existing metaverse studies largely address system architecture, network resource management, and cognitive capability evaluation in isolation. This separation results in a lack of integrated frameworks that can align long-horizon cognitive reasoning with the stringent latency requirements of real-time interaction, often leading to fragmented system designs with limited coordination and adaptability. In parallel, prevailing resource allocation approaches struggle to handle dynamic competition among multiple agents, while conventional evaluation metrics remain insufficient for characterizing the open-ended and context-dependent scene understanding required by agentic AI. In response, this work proposes a unified thing-edge-cloud architecture that embeds agentic AI as a core system principle. Within this framework, we concentrate on two central challenges: enhancing user QoE through edge-based MADRL for dynamic bandwidth allocation and assessing the scene understanding capabilities of MLLMs through a rubric-driven evaluation paradigm.

\begin{figure*}[htbp]
\centering
\includegraphics[width=0.95\textwidth]{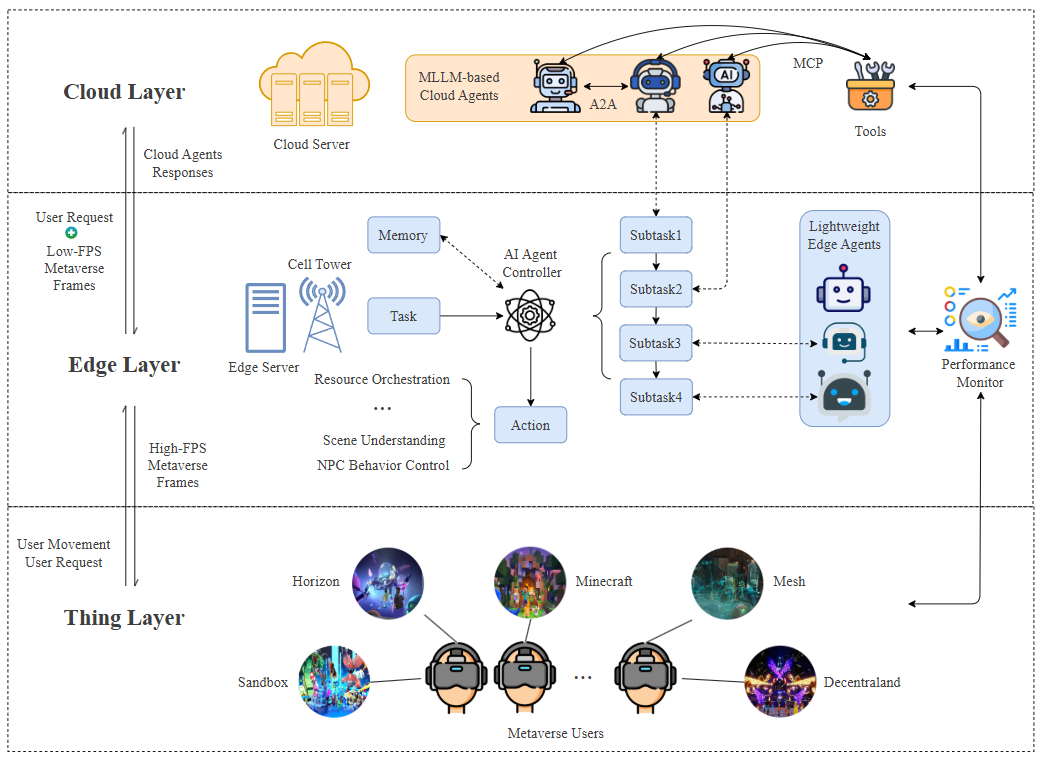}
\caption{Proposed agentic metaverse architecture based on a thing-edge-cloud hierarchy. The framework integrates MLLM-based cognitive agents in the cloud, lightweight agents for real-time execution at the edge, and user interactions at the thing layer. An AI agent controller orchestrates task decomposition, resource allocation, and agent coordination, while a performance monitoring mechanism enables adaptive and closed-loop system operation.}
\label{system}
\end{figure*}

\section{Architecture of the Agentic Metaverse} \label{framework}

The proposed agentic metaverse architecture adopts a hierarchical thing-edge-cloud structure (Fig. \ref{system}), in which heterogeneous agents are deployed across layers with differentiated responsibilities. This layered design enables the system to maintain high QoE while satisfying real-time interaction constraints and large-scale cognitive processing demands. The main components of the architecture are described as follows.

\begin{itemize}

\item Thing layer: serves as the embodied interaction endpoint of the agentic metaverse, where users directly interact with virtual environments through immersive devices such as XR headsets, controllers, and sensors. This layer captures fine-grained user inputs, including motion, gestures, viewpoint changes, and interaction commands, and delivers visual, auditory, and haptic feedback under stringent latency constraints. By grounding system intelligence in real-time physical interaction, the thing layer provides essential perceptual inputs and functions as the input–output interface of the perception–decision–action loop.

\item Edge layer with lightweight edge agents: provides real-time execution capabilities and is deployed on geographically distributed edge servers close to end users. It is designed to support low-latency responsiveness and local adaptability under dynamic network and interaction conditions. Lightweight edge agents operate within this layer to perform time-critical tasks such as adaptive resource control and short-horizon decision-making. These agents prioritize execution efficiency and rapid reaction, enabling stable and continuous interaction while alleviating latency and bandwidth pressure on the cloud layer.

\item Cloud layer with MLLM-based cloud agents: functions as the centralized computation and information backbone of the agentic metaverse. Equipped with abundant computing and storage resources, it supports persistent data management, global state maintenance, and large-scale model execution. MLLM-based cloud agents reside in this layer to perform computationally intensive cognitive tasks, including multimodal reasoning, long-context analysis, and cross-modal information integration. By processing aggregated visual, textual, and interaction data, these agents generate high-level semantic representations that support system-wide cognition and long-term consistency.

\item AI agent controller: acts as the central orchestration component, coordinating heterogeneous agents across the thing-edge-cloud hierarchy to achieve coherent and goal-directed behavior. It maintains a unified view of the system state by continuously tracking user interactions, environmental context, and execution feedback. Based on this global state, the controller performs intent understanding and task planning by decomposing high-level objectives into ordered subtasks with explicit dependencies and timing constraints. For each subtask, the controller dynamically determines whether it should be assigned to cloud or edge agents by jointly considering latency sensitivity, computational cost, context length requirements, data locality, and system load. Runtime monitoring further enables adaptive scheduling and replanning, ensuring coordination across layers.

\end{itemize}

Overall, the proposed framework operates through a hierarchical and iterative processing pipeline that integrates embodied interaction, real-time execution, and cloud-scale cognition. The pipeline begins at the thing layer, where continuous user interactions define the system context through embodied inputs and feedback signals. These signals are locally processed at the edge layer to support low-latency adaptation and responsive execution, while distilled contextual information is propagated to the cloud layer. At the cloud layer, MLLM-based agents perform computationally intensive reasoning over aggregated and historical context to derive high-level semantic representations. Guided by these representations, the agent controller structures tasks, decomposes objectives, and orchestrates cross-layer execution. Execution outcomes and performance feedback are continuously incorporated into the control loop, enabling adaptive replanning and closed-loop coordination across layers. Through this pipeline, the framework unifies perception, reasoning, and action into a coherent agentic intelligence process for immersive metaverse environments.

\section{MADRL-Based Adaptive Bandwidth Allocation} \label{method}

In the resource-constrained agentic metaverse, multiple immersive users simultaneously contend for limited bandwidth, resulting in a highly dynamic and non-stationary network environment. User interactions, network conditions, and rendering demands evolve continuously, creating strong coupling among agents and posing significant challenges for real-time resource allocation. To address these challenges and improve overall user QoE, we adopt multi-agent proximal policy optimization (MAPPO) within a CTDE paradigm \cite{yu2022surprising, wen2021dtde}. By leveraging centralized critics during training, MAPPO effectively stabilizes policy learning in the presence of inter-agent coupling and non-stationarity, while the CTDE paradigm preserves decentralized and low-latency decision execution at runtime.

\begin{figure}[htbp]
    \centering
    \includegraphics[width=0.48\textwidth]{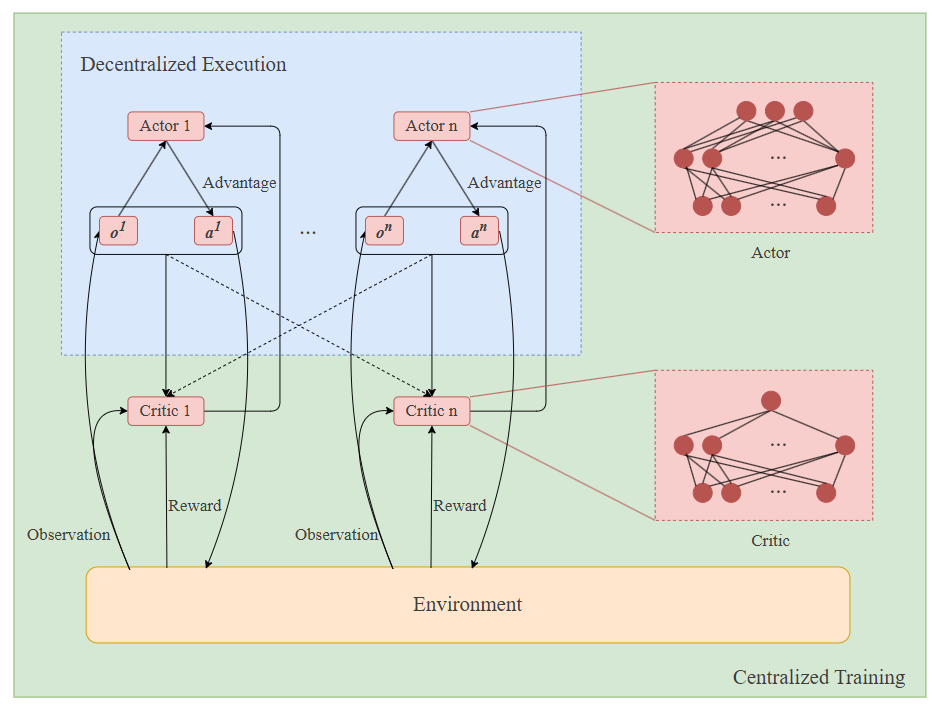} 
    \caption{The proposed MAPPO-based CTDE framework. During the decentralized execution phase (blue area), each actor $i$ independently selects a bitrate action $a^i$ based solely on its local observation $o^i$. Conversely, during centralized training, the centralized critic uses the global state to estimate the value function and compute advantage signals, thereby guiding the actors toward a coordinated policy.}
    \label{fig:ctde_framework}
\end{figure}

We formulate the multi-user bandwidth allocation problem in the agentic metaverse as a decentralized partially observable Markov decision process (Dec-POMDP), which naturally captures partial observability, inter-agent coupling, and decentralized execution constraints. Each immersive user is modeled as an agent $i \in \{1,\dots,N\}$ that operates based on a local observation $o_t^i$ at time step $t$, defined as
\begin{equation}
o_t^i = [b_{t-1}^i,\, y_t^i,\, l_t^i,\, \sigma_t^i,\, p_t^i,\, \eta_t^i],
\end{equation}
where $b_{t-1}^i$ denotes the previously selected bitrate, $y_t^i$ the measured received bitrate, $l_t^i$ the measured motion-to-photon (MTP) latency, $\sigma_t^i$ the network jitter, $p_t^i$ the packet loss rate, and $\eta_t^i$ the number of NACK messages. Together, these variables characterize the agent’s local perception of congestion and streaming quality. Each agent interacts with the environment by selecting bitrate adaptation actions. The joint actions of all agents determine the system-state transition and the resulting shared reward.

Due to the decentralized nature of the system, individual agents cannot directly observe the global network state or the actions of other users. To mitigate partial observability during learning, we introduce a centralized critic that operates on the aggregated global state $s_t = [o_t^1, o_t^2, \dots, o_t^N]$. This representation captures multi-user interference dynamics that are not accessible to any single agent and enables coordinated policy learning under the CTDE paradigm.

At each decision step, each agent selects one of three discrete bitrate adaptation actions: increasing, maintaining, or reducing the current bitrate level. The agents cooperate to maximize a shared system-level reward $r_t$, defined as the average QoE across all users:
\begin{equation}
r_t=\frac{1}{N}\sum_{i=1}^{N}\mathrm{QoE}_t^i.
\end{equation}
Inspired by~\cite{long2025adaptive,chen2019t}, the per-agent QoE model jointly considers visual quality, rendering smoothness, latency, bitrate stability, and packet loss:
\begin{equation}
\label{eq:qoe}
\begin{split}
\mathrm{QoE}_t^i =\; & \omega_1 q(y_t^i)e^{-\frac{u_t^i}{u_{\max}}}
-\omega_2\frac{\lvert f_t^i-f_{\mathrm{target}}^i\rvert}{f_{\mathrm{target}}^i} \\
&-\omega_3\frac{l_t^i}{y_t^i+\xi}
-\omega_4\lvert q(y_t^i)-q(y_{t-1}^i)\rvert
-\omega_5g(p_t^i).
\end{split}
\end{equation}
Here, $q(\cdot)$ maps the received bitrate to logarithmic visual quality, while the normalized frame rate term measures rendering degradation relative to the device-specific target frame rate. The factor $e^{-u_t^i/u_{\max}}$ reduces the visual quality contribution in densely populated regions, where $u_t^i$ denotes the number of nearby users and $u_{\max}=N-1$. The variable $p_t^i$ denotes the packet loss rate, and $g(\cdot)$ applies a disruption penalty only when $p_t^i$ exceeds the predefined threshold $p_{\mathrm{th}}$. The MTP latency $l_t^i$ is expressed in seconds, the received bitrate $y_t^i$ is expressed in Mbps, and $\xi=10^{-6}$ is introduced to avoid division by zero.

To improve training efficiency and scalability, homogeneous agent parameter sharing is adopted. All agents share a single stochastic policy $\pi_\theta$ and a centralized value function $V_\phi$. Advantage estimates are computed using Generalized Advantage Estimation (GAE), leveraging the global reward signal and centralized value predictions:
\begin{equation}
\begin{split}
\hat{A}_t &= \sum_{k=0}^{T-1-t} (\gamma \lambda)^k \delta_{t+k}, \\
\delta_t &= r_t + \gamma V_{\phi_{\mathrm{old}}}(s_{t+1}) - V_{\phi_{\mathrm{old}}}(s_t),
\end{split}
\end{equation}
where $\gamma$ is the discount factor and $\lambda$ controls the bias-variance trade-off.

Policy optimization is performed using the clipped surrogate objective to improve training stability by constraining the magnitude of policy updates. Given a trajectory batch $\mathcal{D}$, the clipped surrogate objective is defined as
\begin{equation}
\begin{aligned}
\mathcal{L}^{\mathrm{CLIP}}(\theta)
= & \; \hat{\mathbb{E}}_{i,t \sim \mathcal{D}} \Big[
\min \Big(
\rho_t^i(\theta)\hat{A}_t, \\
& \; \text{clip}(\rho_t^i(\theta), 1-\epsilon, 1+\epsilon)\hat{A}_t
\Big)
\Big],
\end{aligned}
\end{equation}
where $\rho_t^i(\theta) =
\pi_\theta(a_t^i \mid o_t^i) /
\pi_{\theta_{\mathrm{old}}}(a_t^i \mid o_t^i)$
denotes the probability ratio between the updated and previous policies.

The critic parameters $\phi$ are optimized by minimizing a squared-error regression loss, where the critic $V_\phi(s_t)$ is trained to match an empirical return target constructed from the advantage estimate. Specifically, we define the regression target as
$\hat{R}_t = \hat{A}_t + V_{\phi_{\mathrm{old}}}(s_t)$,
and update the critic by minimizing
\begin{equation}
\mathcal{L}^{\mathrm{VF}}(\phi) =
\frac{1}{|\mathcal{D}|} \sum_{\tau \in \mathcal{D}} \sum_{t=0}^{T-1}
\left( V_\phi(s_t) - \hat{R}_t \right)^2 .
\end{equation}

Through CTDE (Fig. \ref{fig:ctde_framework}), the proposed MAPPO-based approach enables decentralized agents to learn coordinated bitrate adaptation policies that improve collective immersion quality while maintaining network stability under dynamic and congested conditions.

\begin{figure*}[htbp]
\centering
\includegraphics[width=0.95\textwidth]{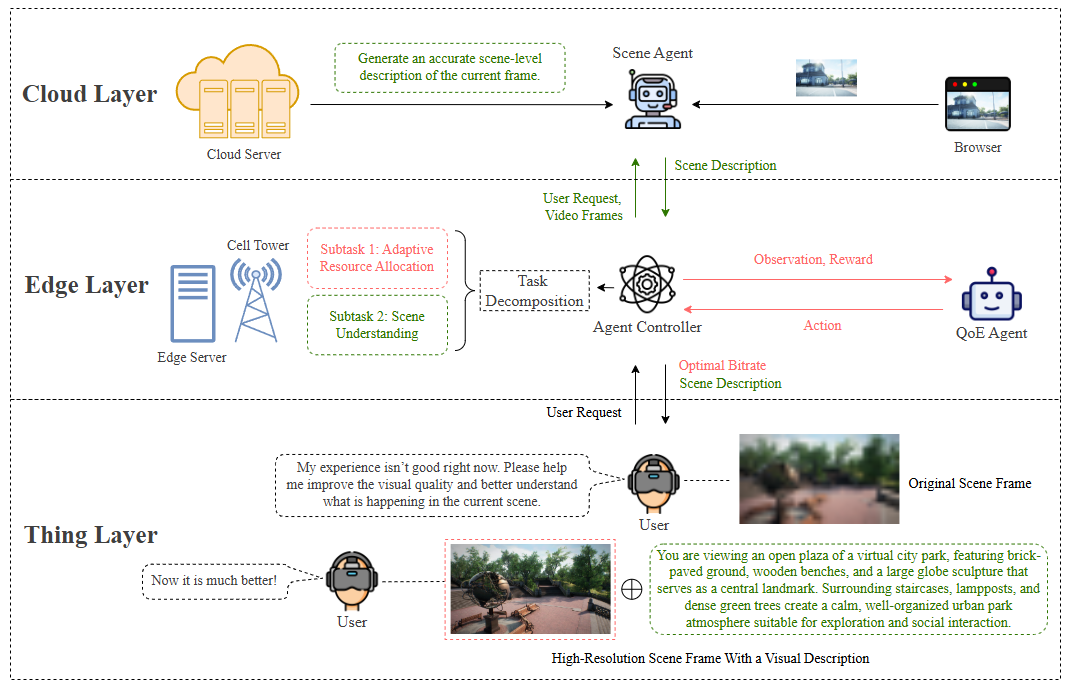}
\caption{An example of agentic metaverse operation under a unified thing-edge-cloud architecture: a user reports a degraded experience, triggering the agent controller to decompose the request into scene understanding and adaptive resource allocation tasks; MLLM-based cloud agents generate scene-level semantic descriptions, while MAPPO-based edge agents adjust users' streaming bitrates in real time, jointly enhancing visual quality and scene interpretability.}
\label{implementation}
\end{figure*}

\section{Case Study: Integrating Adaptive Resource Allocation and Scene Understanding in the Agentic Metaverse}
\label{case}

To illustrate the practical operation of the proposed agentic metaverse architecture, this section presents a representative case study in an immersive interaction scenario, as illustrated in Fig.~\ref{implementation}. The system is implemented using Unreal Engine and WebRTC-based pixel streaming. The virtual environment is rendered on an edge server and streamed to users' XR devices. In this case study, the system involves two specialized agents coordinated by the AI agent controller: a QoE agent deployed at the edge for latency-sensitive adaptive streaming control and a scene understanding agent deployed in the cloud for computationally intensive multimodal semantic analysis. The QoE agent adjusts the streaming bitrate based on real-time network and rendering statistics, while the scene understanding agent analyzes the current metaverse frame and generates a textual description of salient objects, spatial relationships, activities, and contextual information.

The AI agent controller serves as the central orchestration module that connects user intent, system monitoring, and cross-layer agent execution. Its inputs include the following: (1) user interaction signals, such as voice requests or textual commands; (2) interaction context, including the current viewport, recent user actions, and task history; (3) system-level monitoring information, including available bandwidth, latency, jitter, packet loss, frame rate, and edge and cloud workloads; and (4) agent execution feedback, such as whether the QoE agent has successfully applied the selected bitrate adjustment or whether the scene understanding agent has returned a valid semantic response. Based on these inputs, the controller constructs a structured task state and determines whether the user request requires QoE optimization, scene understanding, or both.

The controller produces a structured execution plan rather than a single direct action. Specifically, the plan specifies (1) the agent or agents to be invoked; (2) the execution order of the selected agents; (3) the required input data for each agent, such as the current rendered frame for the scene understanding agent and real-time streaming statistics for the QoE agent; and (4) the timing constraints associated with each task. For example, when a user reports poor visual quality and asks what is happening in the current scene, the controller interprets the request as a joint objective involving both QoE enhancement and semantic understanding. It then activates the edge-side QoE agent to adjust the streaming bitrate and invokes the cloud-side scene understanding agent to analyze the current rendered frame. After task execution, the controller integrates the resulting system actions and user-facing responses, such as an applied bitrate adjustment, a scene-level textual description, or a combined outcome.

The controller follows an event-driven decision process. A new decision cycle is triggered when a user request arrives, when the monitoring mechanism detects significant performance degradation, or when an invoked agent fails to return a valid result within the expected time budget. For latency-sensitive control, the QoE agent can operate continuously at the edge, whereas the cloud-based scene understanding agent is invoked on demand because it requires additional computation, introduces response latency, and incurs computational costs. This design avoids unnecessary invocations of the cloud-based agent and allows the controller to balance user experience, response latency, and computational cost.

The optimization objective of the controller is to improve overall user-centric performance by jointly considering QoE, scene understanding latency, and cloud-side resource cost. In this case study, QoE reflects the perceived quality of immersive streaming, including visual clarity, rendering smoothness, and interaction responsiveness. Scene understanding latency is defined as the time interval between the issuance of a scene understanding request and the delivery of the corresponding textual description. Resource cost mainly refers to the cloud-side computational resources consumed by the MLLM-based scene understanding agent. Therefore, the controller aims to select an execution plan that improves QoE and provides timely semantic feedback while avoiding unnecessary cloud computation.

After the execution plan is generated, the selected agents execute their assigned tasks under the coordination of the controller. The edge-side QoE agent observes real-time streaming statistics and applies the proposed MADRL-based policy to adapt the streaming bitrate under dynamic network conditions. When invoked, the cloud-side scene understanding agent processes the current rendered frame and returns a structured semantic description to the controller. When both agents are activated, the controller integrates the QoE adaptation result with the semantic response and delivers the final outcome to the user. Through this closed-loop process, the proposed system demonstrates how the AI agent controller coordinates edge-level adaptive execution with cloud-level cognitive reasoning to support both immersive quality improvement and intelligent scene interpretation. Subsections A and B present the experimental implementation and evaluation of the adaptive resource allocation and MLLM-based scene understanding components.

\subsection{Adaptive Resource Allocation} \label{case_A}
\subsubsection{Experimental Setup}

In our experiments, a virtual city park is developed in Unreal Engine as a representative metaverse environment and deployed on a rendering server equipped with an NVIDIA GeForce RTX~3090 GPU. Four users interact with the environment using one HoloLens~2, two Meta Quest~2 headsets, and one HTC Vive headset. The XR devices are connected to a TP-Link router through wireless links. WebRTC-based Pixel Streaming transmits rendered scene frames from the server to the clients and forwards user interaction and movement data from the clients to the corresponding Unreal Engine instances. The instrumentation pipeline collects the received bitrate, frame rate, packet loss rate, jitter, and NACK count at one-second intervals through the WebRTC statistics interface. MTP latency is measured using synchronized input and display timestamps. All measurements are aligned with the corresponding user sessions and control intervals before being provided to the agents as runtime observations. Communication between the agents and Unreal Engine is implemented using Socket.IO\footnote{\url{https://python-socketio.readthedocs.io/en/latest/}}, which supports the exchange of monitoring data, bitrate adaptation decisions, and execution feedback.

\begin{table}[htbp]
\centering
\caption{Typical network conditions for metaverse streaming.}
\label{network_conditions}
\begin{adjustbox}{width=0.48\textwidth}
\begin{tabular}{|c|c|c|c|c|c|}
\hline
Scenario & Bandwidth (Mbps) & Latency (ms) & Jitter (ms) & Packet Loss (\%) & Burst Loss (\%) \\
\hline
S1 & 100-200 & 10-30 & 2-5 & 0.1 & 0 \\
\hline
S2 & 50-100 & 30-50 & 5-10 & 0.5 & 0.5 \\
\hline
S3 & 20-80 & 50-100 & 10-20 & 1 & 1 \\
\hline
S4 & 200-500 & 5-10 & 1-3 & 0.1 & 0 \\
\hline
S5 & $100 \rightarrow 30$ & $50 \rightarrow 100$ & $5 \rightarrow 20$ & $0.5 \rightarrow 5$ & 10 \\
\hline
S6 & $30 \rightarrow 100$ & $100 \rightarrow 20$ & $20 \rightarrow 5$ & $2 \rightarrow 0.5$ & $5 \rightarrow 0$ \\
\hline
\end{tabular}
\end{adjustbox}
\end{table}

To evaluate streaming performance under heterogeneous network conditions, we construct six representative scenarios that approximate common connectivity patterns in immersive applications, as summarized in Table~\ref{network_conditions}. Bandwidth, latency, jitter, packet loss, and burst loss are configured using Clumsy on a Windows gateway located between the rendering server and the XR clients. S1 represents a high-performance cloud environment with high bandwidth, low latency, and limited jitter, whereas S2 models a Wi-Fi~6 connection with moderate latency and mild network instability. S3 emulates a 4G LTE network with constrained and fluctuating bandwidth, higher latency, and noticeable jitter. S4 represents a 5G edge environment with a bandwidth of up to 500~Mbps and single-digit latency. S5 models progressive network congestion, during which the available bandwidth decreases from 100 to 30~Mbps, while latency, jitter, and packet loss increase. S6 represents network recovery, during which the available bandwidth gradually increases and the other network impairments decrease. These controlled scenarios enable a systematic evaluation under both stable and dynamically varying network conditions.

The proposed MAPPO method follows the CTDE paradigm. Because the agents are homogeneous, they share an actor network that maps each six-dimensional local observation to a probability distribution over three discrete bitrate adaptation actions: decrease, maintain, or increase the current bitrate level. During centralized training, the critic receives the concatenated observations of all four users, whereas each agent uses only its local observation during decentralized execution. Both the actor and critic networks contain two fully connected hidden layers with 128 neurons per layer. The actor uses $\tanh$ activation functions in the hidden layers and a softmax output layer, whereas the critic uses ReLU activation functions and a linear output layer. GAE and the clipped PPO surrogate objective are adopted to improve training stability. The main parameters of the QoE reward and MAPPO implementation are summarized in Table~\ref{tab:mappo_setup}. For a fair comparison, MAPPO, IPPO, and SAC use the same observation space, action space, QoE formulation, training budget, and network traces.

\begin{table}[htbp]
\centering
\caption{QoE and MAPPO implementation parameters.}
\label{tab:mappo_setup}
\footnotesize
\setlength{\tabcolsep}{3pt}
\renewcommand{\arraystretch}{1.08}
\resizebox{\columnwidth}{!}{
\begin{tabular}{|l|c|}
\hline
Parameter & Value \\
\hline
QoE weights $(\omega_1,\omega_2,\omega_3,\omega_4,\omega_5)$ & $(1.0,0.4,0.2,0.6,0.5)$ \\
\hline
Visual quality mapping $q(y)$ & $\ln(y/y_{\min})$ \\
\hline
Minimum bitrate $y_{\min}$ & 5 Mbps \\
\hline
Packet loss rate mapping $g(p)$ & $\max(0,p-p_{\mathrm{th}})$ \\
\hline
Packet loss rate threshold $p_{\mathrm{th}}$ & 0.02 \\
\hline
Maximum user density $u_{\max}$ & 3 \\
\hline
Numerical constant $\xi$ & $10^{-6}$ \\
\hline
Shared actor architecture & $6$-$128$-$128$-$3$ \\
\hline
Centralized critic architecture & $24$-$128$-$128$-$1$ \\
\hline
Actor hidden/output activation & $\tanh$/softmax \\
\hline
Critic hidden/output activation & ReLU/linear \\
\hline
Optimizer & Adam \\
\hline
Actor/critic learning rate & $3\times10^{-4}$ \\
\hline
Discount factor $\gamma$ & 0.95 \\
\hline
GAE parameter $\lambda$ & 0.95 \\
\hline
PPO clipping parameter $\epsilon$ & 0.20 \\
\hline
Entropy coefficient & 0.01 \\
\hline
Mini-batch size & 40 \\
\hline
Rollout length & 40 steps \\
\hline
Optimization epochs & 10 per update \\
\hline
Maximum gradient norm & 0.5 \\
\hline
Training budget per seed & 330 episodes $\times$ 40 steps \\
\hline
Random seeds & $\{11,25,37,54,72\}$ \\
\hline
Evaluation runs & 5 runs per scenario \\
\hline
\end{tabular}
}
\end{table}

Each learning-based method is independently trained using the five random seeds listed in Table~\ref{tab:mappo_setup}. For each seed, the resulting policy is evaluated once under every network scenario. Deterministic baselines such as GCC and BBR are evaluated using the same five network traces to ensure a consistent comparison. The reported results are averaged over five runs, and the corresponding 95\% confidence intervals are calculated using Student's $t$-distribution with four degrees of freedom.

\begin{figure*}[t]
    \centering

    \hspace*{0.04\textwidth}
    \includegraphics[width=0.85\textwidth]{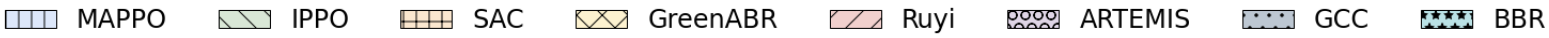}

    \vspace{0.9em}

    \begin{subfigure}[t]{0.32\textwidth}
        \centering
        \includegraphics[width=\linewidth]{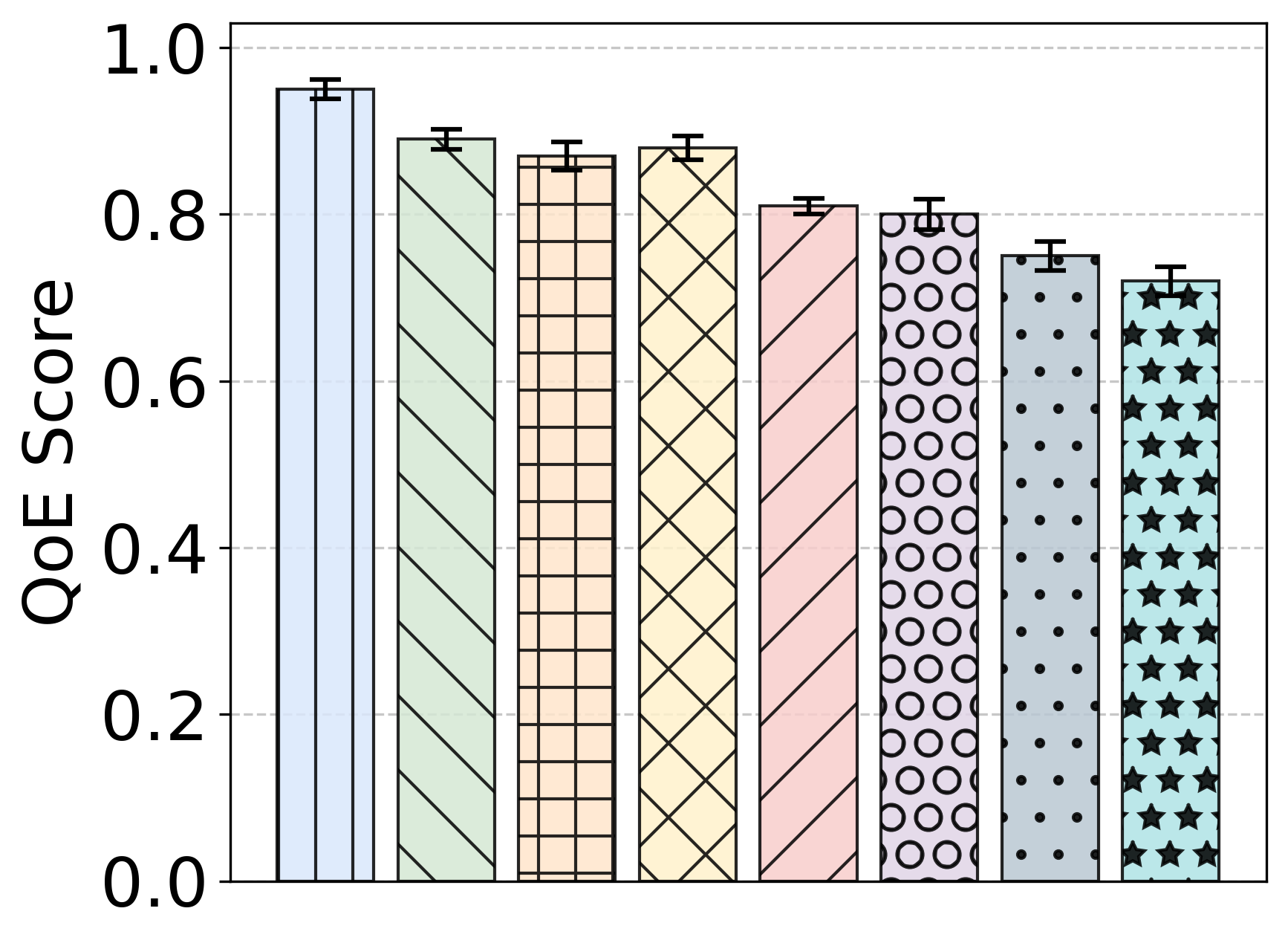}
        \caption{Scenario S1.}
        \label{fig:qoe_a}
    \end{subfigure}
    \hfill
    \begin{subfigure}[t]{0.32\textwidth}
        \centering
        \includegraphics[width=\linewidth]{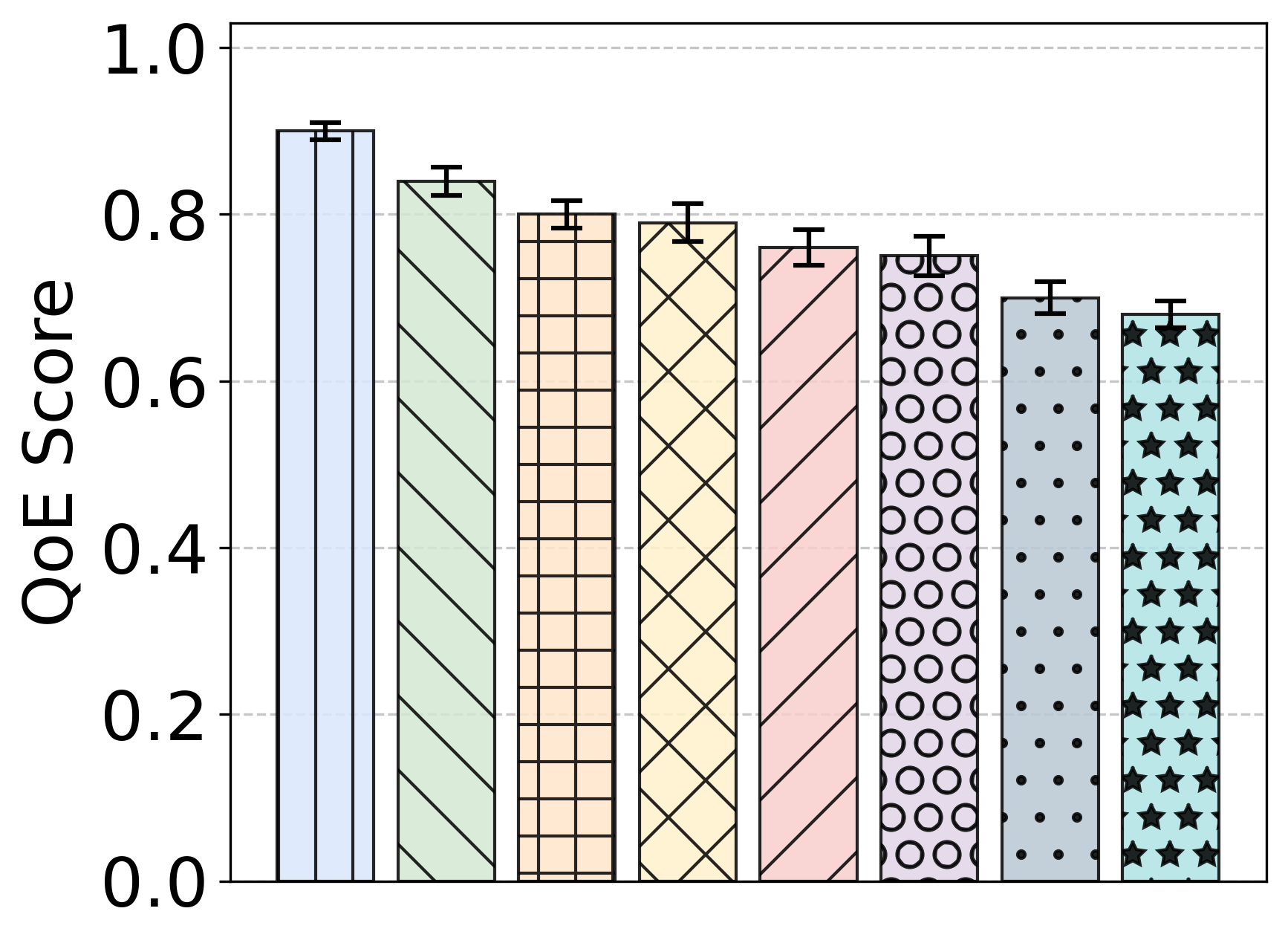}
        \caption{Scenario S2.}
        \label{fig:qoe_b}
    \end{subfigure}
    \hfill
    \begin{subfigure}[t]{0.32\textwidth}
        \centering
        \includegraphics[width=\linewidth]{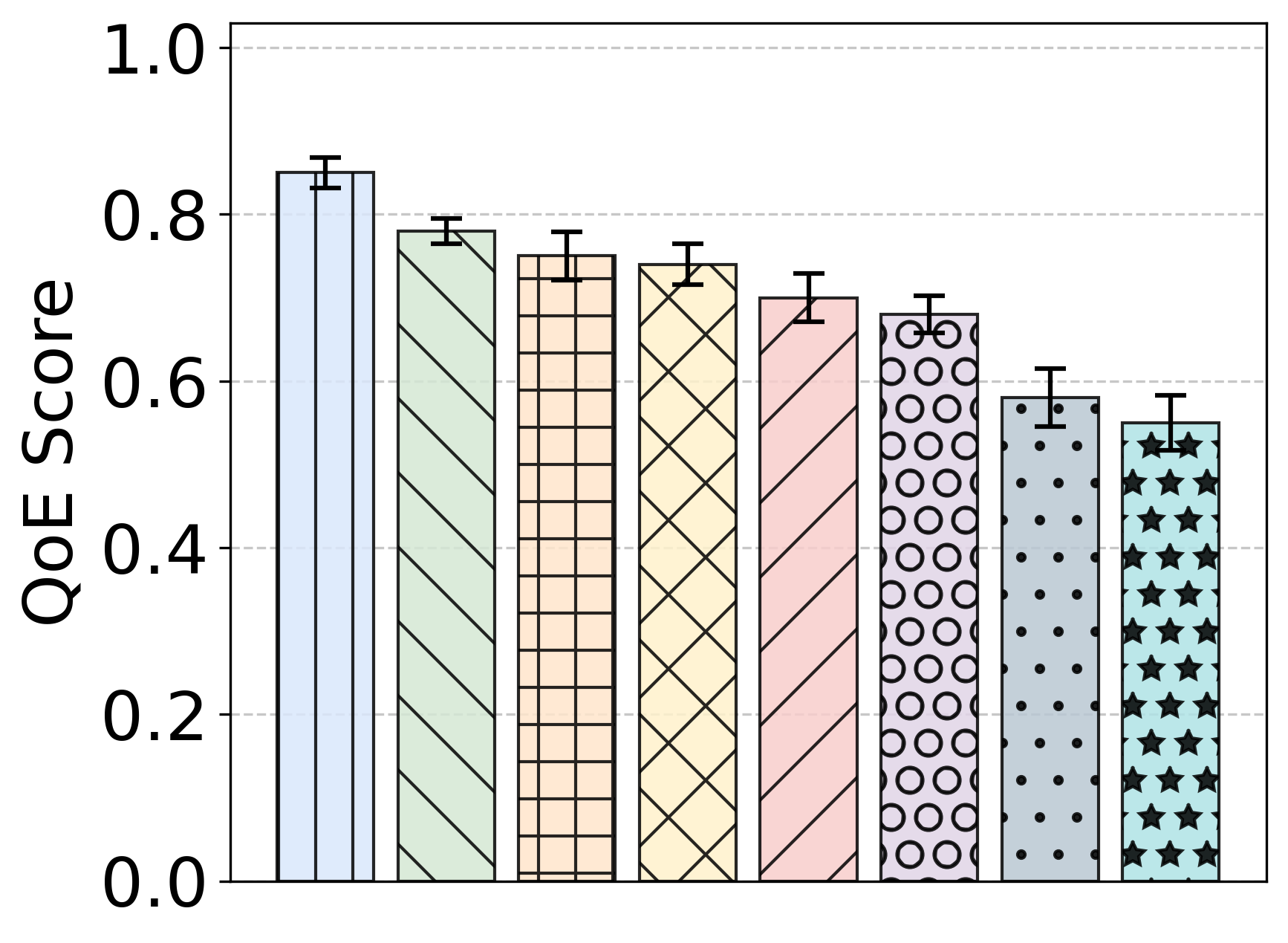}
        \caption{Scenario S3.}
        \label{fig:qoe_c}
    \end{subfigure}

    \vspace{1em}

    \begin{subfigure}[t]{0.32\textwidth}
        \centering
        \includegraphics[width=\linewidth]{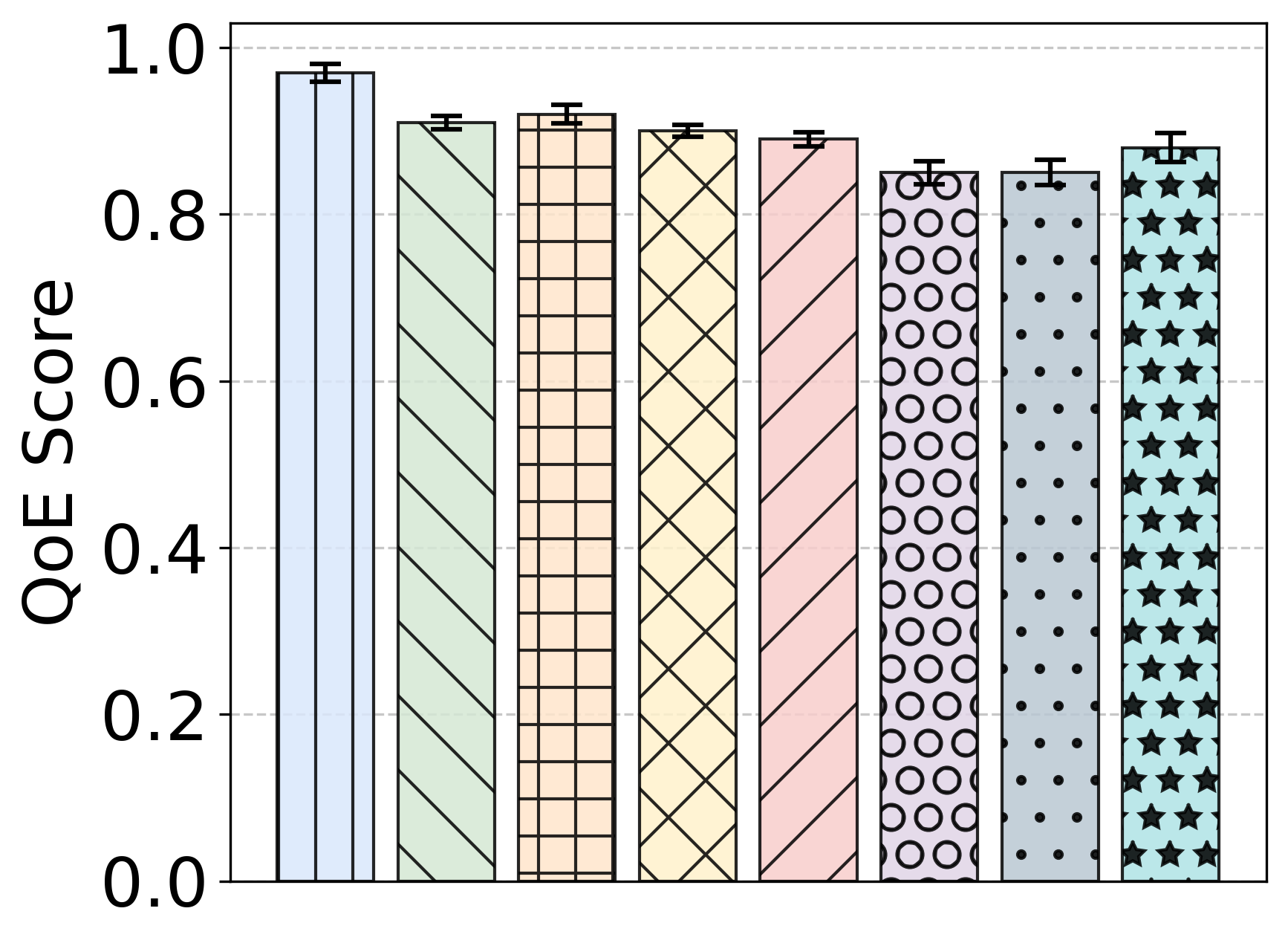}
        \caption{Scenario S4.}
        \label{fig:qoe_d}
    \end{subfigure}
    \hfill
    \begin{subfigure}[t]{0.32\textwidth}
        \centering
        \includegraphics[width=\linewidth]{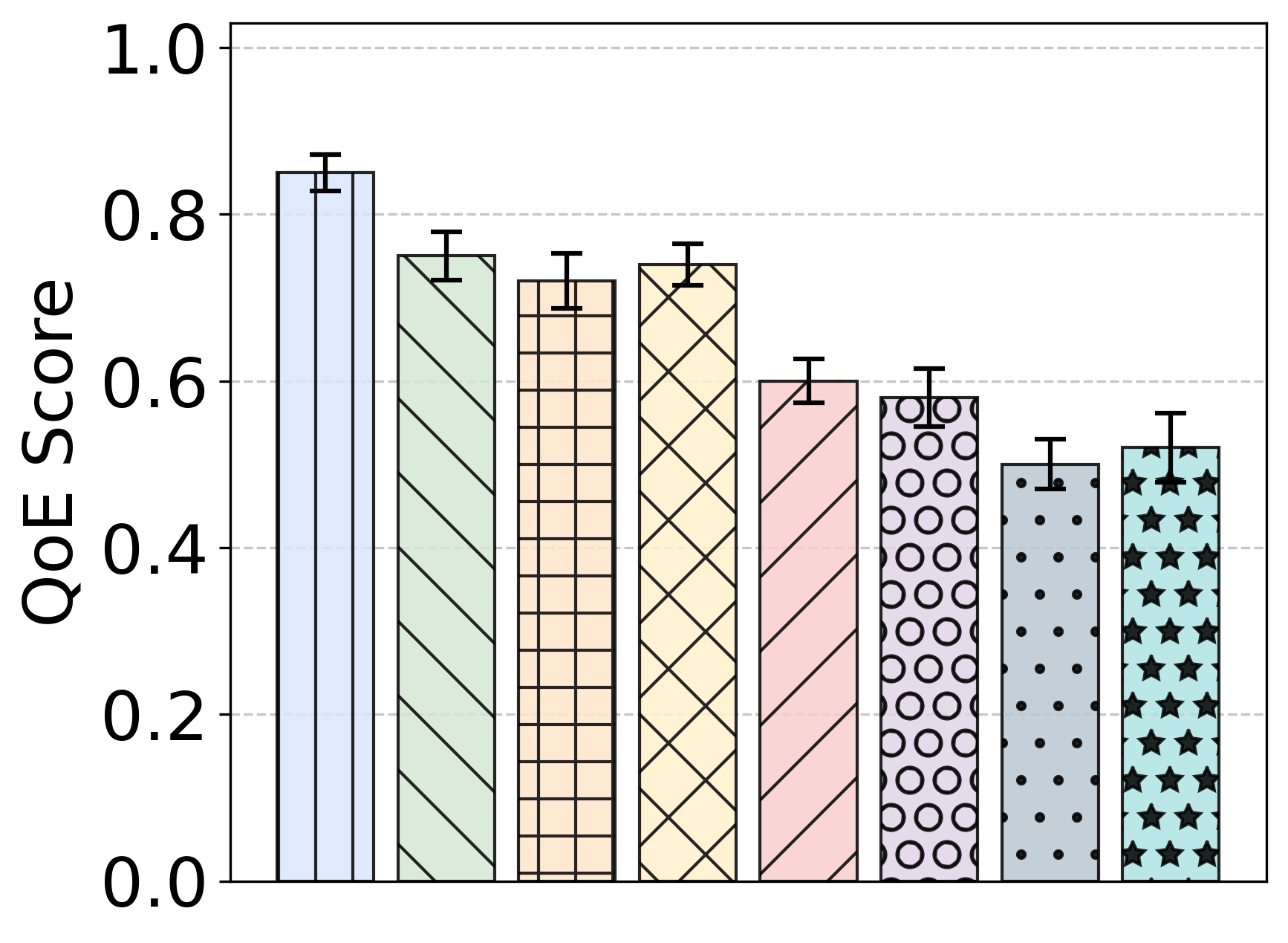}
        \caption{Scenario S5.}
        \label{fig:qoe_e}
    \end{subfigure}
    \hfill
    \begin{subfigure}[t]{0.32\textwidth}
        \centering
        \includegraphics[width=\linewidth]{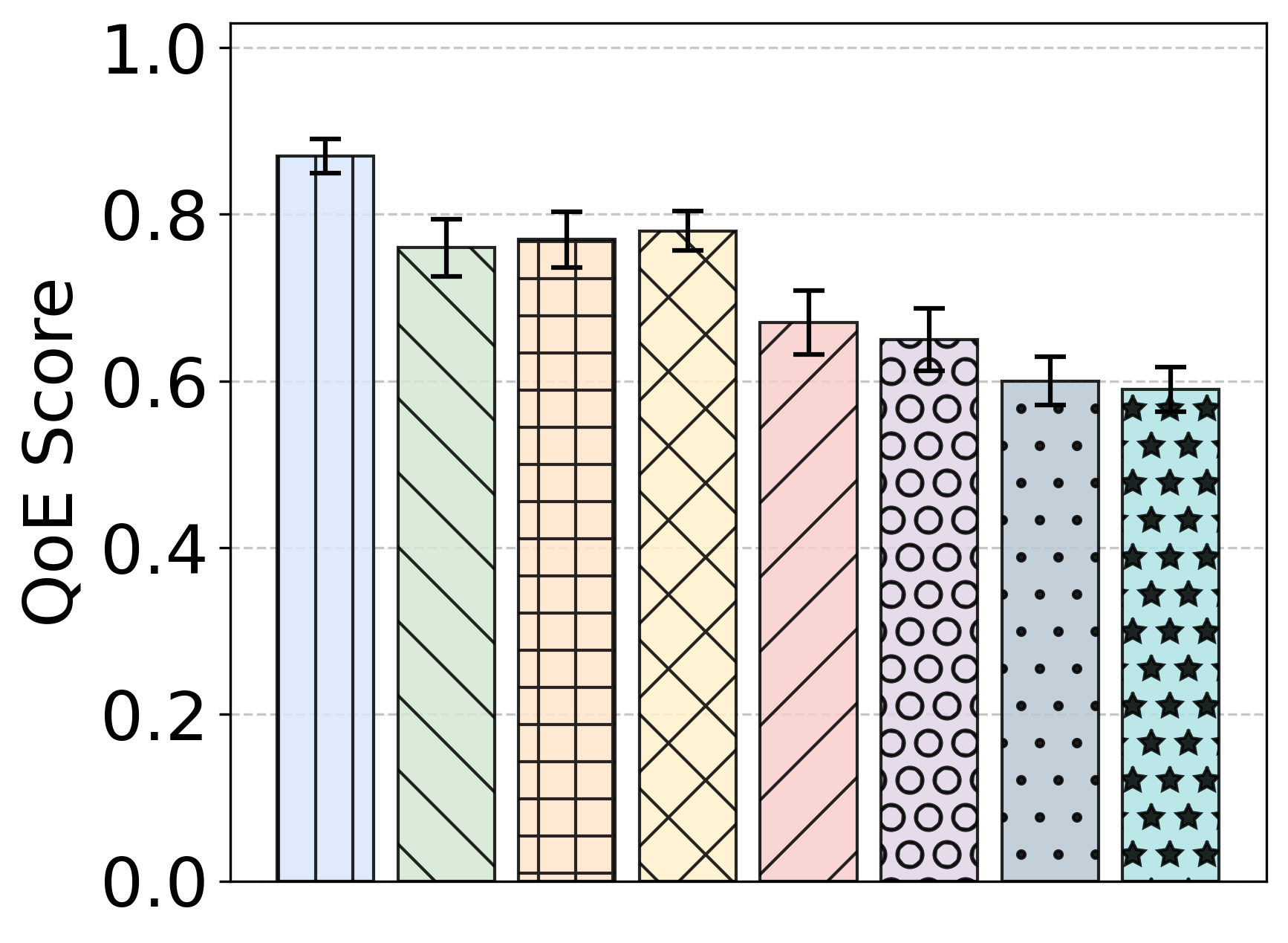}
        \caption{Scenario S6.}
        \label{fig:qoe_f}
    \end{subfigure}

    \caption{Comparison of user QoE achieved by MAPPO and baseline streaming methods across six representative network scenarios: (a) high-performance cloud environment (S1), (b) Wi-Fi 6 residential network (S2), (c) 4G LTE mobile access (S3), (d) 5G edge-enhanced connectivity (S4), (e) bandwidth degradation due to congestion (S5), and (f) post-congestion recovery phase (S6).}
    \label{compare}
\end{figure*}

\subsubsection{Resource Allocation Evaluation Baselines}

To evaluate the proposed method, we compare it with seven representative baseline algorithms spanning RL-based decision-making, adaptive bitrate control, and network congestion control. Independent Proximal Policy Optimization (IPPO) serves as a decentralized learning baseline in which each agent learns its policy independently using only local observations. Soft Actor-Critic (SAC) is included as an entropy-regularized RL baseline in which agents are trained independently without centralized coordination. To ensure consistency with MAPPO, SAC employs a categorical policy over the same three discrete bitrate adaptation actions. By jointly maximizing the expected return and policy entropy, SAC encourages effective exploration and improves learning stability in stochastic and dynamic network environments~\cite{haarnoja2018soft}. GreenABR incorporates energy awareness into adaptive bitrate control by jointly considering perceptual video quality and device power consumption~\cite{turkkan2022greenabr}. Ruyi incorporates user-level QoE preferences into adaptive bitrate selection. It predicts the effects of candidate bitrate actions on multiple quality metrics and selects the action that maximizes preference-aware QoE without requiring model retraining for each user~\cite{song2024ruyi}. ARTEMIS focuses on live-stream optimization by dynamically adjusting bitrate ladders according to content characteristics and real-time delivery statistics~\cite{tashtarian2024artemis}. In addition, two congestion-control baselines commonly used in real-time streaming are included. Google Congestion Control (GCC) adjusts sending rates based on network delay trends using adaptive thresholds~\cite{carlucci2016analysis}, whereas Bottleneck Bandwidth and Round-Trip Propagation Time (BBR) estimates the bottleneck bandwidth and propagation delay to determine pacing rates that balance throughput and latency~\cite{cardwell2017bbr}.

\subsubsection{Resource Allocation Evaluation Results}

As shown in Fig.~\ref{compare}, the overall QoE values obtained during online testing across different network environments are normalized to the range $[0,1]$ to ensure comparability across network conditions. On this normalized scale, MAPPO consistently achieves the strongest performance among all evaluated methods. In the high-bandwidth and low-latency scenarios S1 and S4, MAPPO achieves QoE values of approximately 0.95 and 0.97, respectively. These values are noticeably higher than those of IPPO, SAC, and GreenABR, whose scores mostly range from 0.87 to 0.92. GCC and BBR exhibit weaker performance under the same conditions, with QoE values ranging from 0.72 to 0.85.

Under less favorable conditions, such as S2 and S3, where bandwidth variations and network delays are more pronounced, MAPPO maintains QoE values of approximately 0.90 and 0.85, respectively. In comparison, the performance of IPPO and SAC declines, while GreenABR, Ruyi, and ARTEMIS achieve values ranging from approximately 0.68 to 0.79. These results indicate that MAPPO is more resilient to rapid bandwidth fluctuations and moderate network delays that may otherwise reduce frame stability and increase rebuffering.

The advantage of MAPPO becomes more evident in scenarios involving abrupt changes in network conditions. Under the congestion scenario S5, MAPPO maintains a QoE value of approximately 0.85, whereas the other RL-based methods exhibit greater instability and the traditional congestion-control baselines fall below 0.55. During the network recovery scenario S6, MAPPO restores high-quality streaming more rapidly than the other methods, reaching a QoE value of approximately 0.87. In comparison, IPPO, SAC, and GreenABR stabilize at values between approximately 0.76 and 0.78, while GCC and BBR remain the slowest methods to adapt. Taken together, these results demonstrate that MAPPO responds more effectively to both steady-state variations and abrupt network disruptions, providing smoother bitrate adaptation and more reliable QoE than the evaluated reinforcement learning, heuristic, and transport-layer approaches. These results also demonstrate that MAPPO is well suited to metaverse applications that require a seamless user experience and consistent rendering quality under time-varying network conditions.

\subsection{Evaluating MLLMs in the Agentic Metaverse}
\label{evaluation}

\subsubsection{Metaverse Understanding Dataset Construction}

To evaluate the scene understanding capabilities of MLLMs in metaverse environments, we construct a dedicated metaverse scene dataset based on the virtual city park. The environment comprises pedestrian walkways, open plazas, street furniture, buildings, vegetation, and multiple types of dynamic entities, such as avatars and vehicles. These elements provide diverse visual structures and interaction patterns representative of urban public spaces. We simulate immersive multi-user sessions and capture rendered visual data from multiple viewpoints that reflect common metaverse perspectives. From these sessions, we uniformly sample 400 high-quality frames directly from the rendering pipeline under the S4 5G edge scenario. The sampled frames cover a wide range of spatial layouts, object configurations, agent interactions, and motion states.

\subsubsection{Representative MLLMs}

We select 14 representative MLLMs and use them to generate scene descriptions for each metaverse frame. Model selection is guided by two considerations: popularity and architectural diversity. This selection covers both widely adopted models and heterogeneous multimodal design paradigms. The selected MLLMs are grouped into three categories. The first category comprises closed-source frontier models, including GPT-5-mini and Gemini-2.5-Pro, which represent proprietary systems with strong visual perception and open-ended reasoning capabilities~\cite{openai2025gpt5,team2023gemini}. The second category consists of large-scale open-source models, such as Qwen2-VL-72B and LLaVA-v1.5-13B. These models employ high-capacity architectures that support fine-grained visual grounding and rich cross-modal representations while facilitating reproducible academic evaluation~\cite{wang2024qwen2,liu2024improved}. The third category includes lightweight open-source models, exemplified by LLaVA-v1.5-7B and Yi-VL-6B. These models prioritize parameter efficiency and accessibility, offering complementary perspectives on multimodal scene understanding under constrained computational budgets~\cite{young2024yi}.


\subsubsection{MLLM Evaluation Protocol Design}

To assess the scene understanding capabilities of MLLMs in metaverse environments, we define four semantic evaluation dimensions that jointly capture perceptual fidelity and scene-level reasoning:

\begin{itemize}

\item Object recognition: evaluates whether a model correctly identifies salient entities in the scene, including static environmental elements such as buildings, pathways, and furniture, as well as dynamic agents such as avatars and vehicles. Emphasis is placed on recognizing functionally relevant entities that contribute to scene semantics rather than on exhaustively enumerating all visible objects.

\item Spatial reasoning: assesses the model's ability to infer meaningful spatial relationships among entities, including relative positions, distances, orientations, and containment relations. This dimension evaluates whether the generated spatial descriptions are geometrically consistent with the underlying scene layout.

\item Activity understanding: measures how effectively the model recognizes ongoing actions and interactions involving agents, such as movement, co-presence, and agent-environment interactions. The focus is on correctly identifying interaction patterns that are central to scene dynamics rather than transient or incidental movements.

\item Holistic coherence: evaluates the overall consistency, plausibility, and integrative quality of the generated description. This dimension assesses whether individual observations are combined into a coherent scene-level interpretation that accurately reflects the context, dynamics, and functional structure of the environment without producing contradictory or fragmented narratives.

\end{itemize}

Based on these semantic criteria, we adopt a pairwise comparison protocol under an MLLM-as-a-judge paradigm. For each metaverse frame, all candidate MLLMs are prompted with an identical instruction to generate a holistic scene-level description. The descriptions generated by two candidate models are then jointly presented to a judge MLLM, GPT-5.2, which is instructed to compare their overall scene understanding quality and select the superior output.


Pairwise comparison is preferred over absolute scoring because open-ended scene descriptions do not have a unique ground-truth reference. Absolute scores are therefore susceptible to scale inconsistency, calibration drift, and sample-dependent bias. In contrast, relative judgments are more stable because they compare semantic quality under identical visual inputs and task conditions~\cite{ge2025mllm}. In our evaluation, LLaVA-v1.5-13B is adopted as a fixed baseline model. All other MLLMs are compared with this baseline and with one another across the dataset.

Although pairwise win rates provide an intuitive indication of relative performance, they do not produce a consistent global ranking across multiple models. To address this limitation, we adopt a bootstrap-based Elo rating framework following Chatbot Arena~\cite{zheng2023judging}. In our evaluation, 400 pairwise outcomes are collected for each non-anchor model. To assess the stability of the resulting Elo ratings, we perform 1,000 bootstrap iterations. In each iteration, the pairwise outcomes are resampled with replacement using a sample size equal to that of the original comparison set, and the Elo ratings are recomputed. The Elo model estimates the latent relative performance of each model from repeated comparisons without requiring absolute ground-truth labels. Given two models $i$ and $j$ with ratings $R_i$ and $R_j$, respectively, the expected probability that model $i$ is preferred over model $j$ is defined as
\begin{equation}
E_i = \frac{1}{1 + 10^{(R_j-R_i)/400}}.
\end{equation}
After each comparison, the rating of model $i$ is updated as
\begin{equation}
R_i^{\prime} = R_i + K\left(S_i-E_i\right),
\end{equation}
where $S_i \in \{0,0.5,1\}$ represents the observed result for model $i$, corresponding to a loss, tie, or win, respectively, and $K$ controls the rating update step size. The rating of model $j$ is updated analogously.

\begin{table}[t]
\centering
\caption{Pairwise comparison results on metaverse scene understanding.}
\label{tab:results}
\begin{tabular}{|l|c|c|c|c|c|}
\toprule
Model & Win / Tie / Loss & Win Rate & Elo Score \\
\midrule
Gemini-2.5-Pro              & 368 / 25 / 7   & 0.92 & 1420 \\
GPT-5-mini                  & 344 / 15 / 41  & 0.86 & 1385 \\
Claude-Sonnet-4.5           & 336 / 21 / 43  & 0.84 & 1368 \\
Gemini-2.5-Flash            & 324 / 30 / 46  & 0.81 & 1342 \\
LLaVA-v1.6-34B              & 312 / 35 / 53  & 0.78 & 1305 \\
Qwen2-VL-72B                & 304 / 49 / 47  & 0.76 & 1287 \\
\midrule
LLaVA-v1.5-13B (anchor)     & / & 0.50 & / \\
\midrule
Gemini-1.0-Pro              & 176 / 51 / 173 & 0.44 & 1156 \\
Qwen-VL-Chat                & 164 / 72 / 164 & 0.41 & 1232 \\
Phi-3-Medium                & 152 / 77 / 171 & 0.38 & 1108 \\
Yi-VL-6B                    & 140 / 93 / 167 & 0.35 & 1085 \\
MiniGPT-v2                  & 124 / 94 / 182 & 0.31 & 1062 \\
Cheetor                     & 112 / 145 / 143 & 0.28 & 1095 \\
LLaVA-v1.5-7B               & 104 / 118 / 178 & 0.26 & 1018 \\
\bottomrule
\end{tabular}
\end{table}

\subsubsection{MLLM Evaluation Results}

As shown in Table~\ref{tab:results}, the pairwise evaluation results reveal clear performance stratification among the considered MLLMs. Overall, closed-source frontier models occupy the upper tier. Gemini-2.5-Pro achieves the strongest performance, with a win rate of 0.92 and an Elo rating of 1420. GPT-5-mini ranks second, with a win rate of 0.86 and an Elo rating of 1385, followed by Claude-Sonnet-4.5, with a win rate of 0.84 and an Elo rating of 1368. These models consistently outperform the other evaluated models in object recognition, spatial reasoning, activity understanding, and holistic scene interpretation, demonstrating their stronger ability to integrate complex and dynamic scene information.

Among the open-source models, LLaVA-v1.6-34B and Qwen2-VL-72B perform particularly well, achieving win rates of 0.78 and 0.76, respectively. Both outperform the fixed baseline model, LLaVA-v1.5-13B, which achieves a win rate of 0.50. These results suggest that greater model capacity and richer cross-modal representations are associated with stronger scene-level understanding in metaverse environments. In contrast, models ranked below the baseline exhibit substantially weaker performance. Lightweight or earlier-generation models, such as LLaVA-v1.5-7B with a win rate of 0.26, MiniGPT-v2 with 0.31, and Yi-VL-6B with 0.35, show less consistent global coherence and weaker interpretation of multi-agent interactions, reflecting their limitations in complex and open-ended scenes. Across all models, Spearman's rank correlation between the win rates and Elo ratings reaches $\rho=0.97$, indicating strong consistency between the pairwise preference outcomes and the resulting global ranking.

\subsubsection{MLLM Benchmark Validity and Robustness Analysis}

To validate the effectiveness of the proposed MLLM benchmarking framework, we conduct a human validation study using expert judgments as a reference. Three human experts with experience in immersive systems and multimodal perception independently assess 100 randomly sampled metaverse frames and their corresponding candidate-response pairs using the same visual inputs and task instructions as in the benchmark. The expert judgments are aggregated through majority voting to establish a human-consensus decision for each comparison.

We compare the human-consensus decisions with judgments generated by GPT-5.2 under two evaluation settings: (1) GPT-5.2 guided by the proposed metaverse-specific semantic evaluation criteria and (2) GPT-5.2 operating without explicit criteria and relying solely on its general preference. When guided by the proposed criteria, GPT-5.2 achieves an agreement rate of 87.6\% with human consensus. Removing the explicit criteria reduces the agreement rate to 78.9\%, representing a decrease of 8.7 percentage points. These results indicate that the structured judge achieves high consistency with expert judgments when evaluating comparative metaverse scene understanding. The performance difference between the two settings further demonstrates that the proposed criteria provide meaningful task-specific guidance, directing the judge model toward semantically relevant aspects of metaverse scenes.

\begin{figure}[htbp]
\centering

\includegraphics[width=0.45\textwidth]{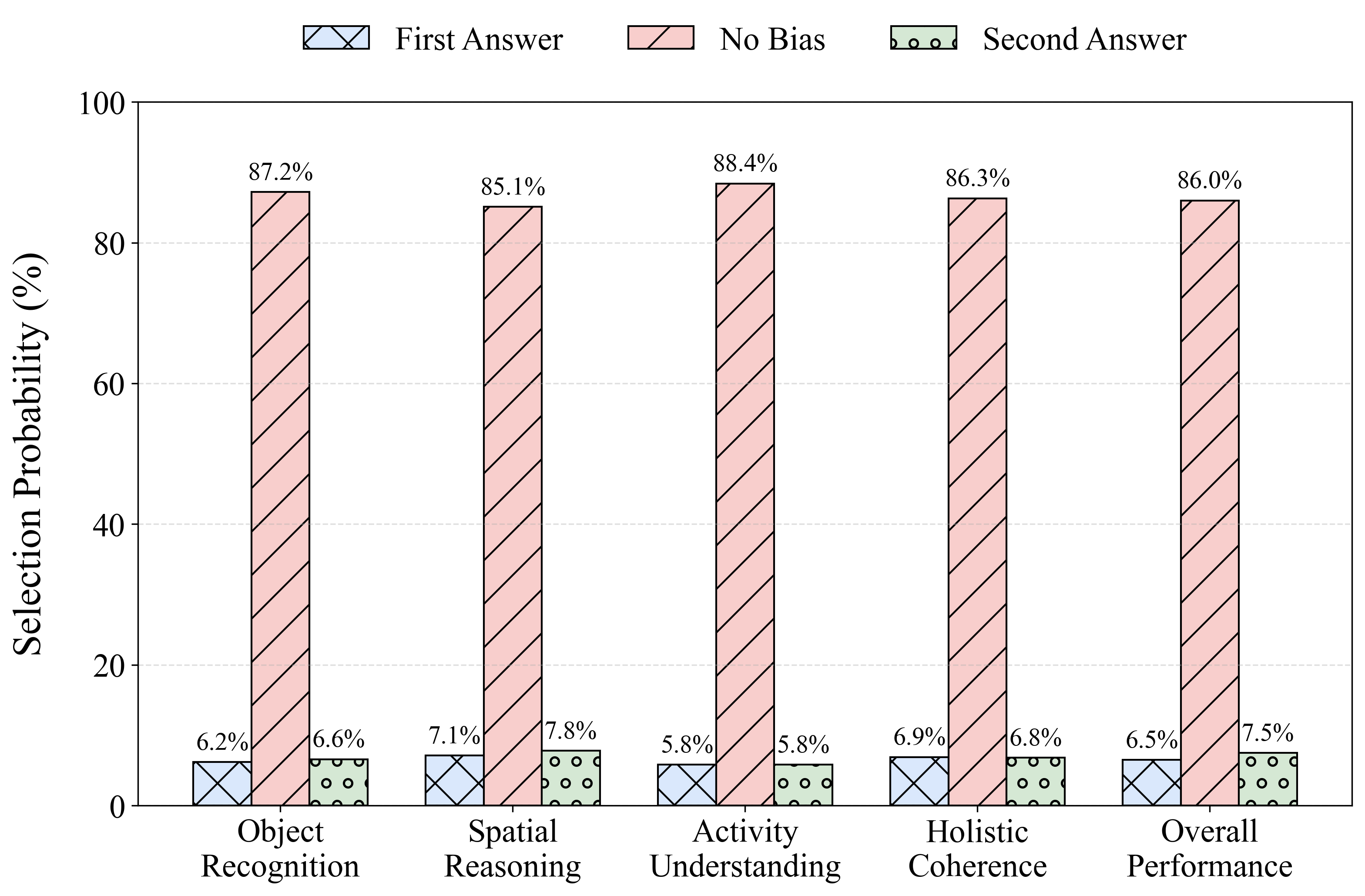}
\\
\vspace{0.2cm}
(a) Position bias.

\vspace{0.6cm}

\includegraphics[width=0.45\textwidth]{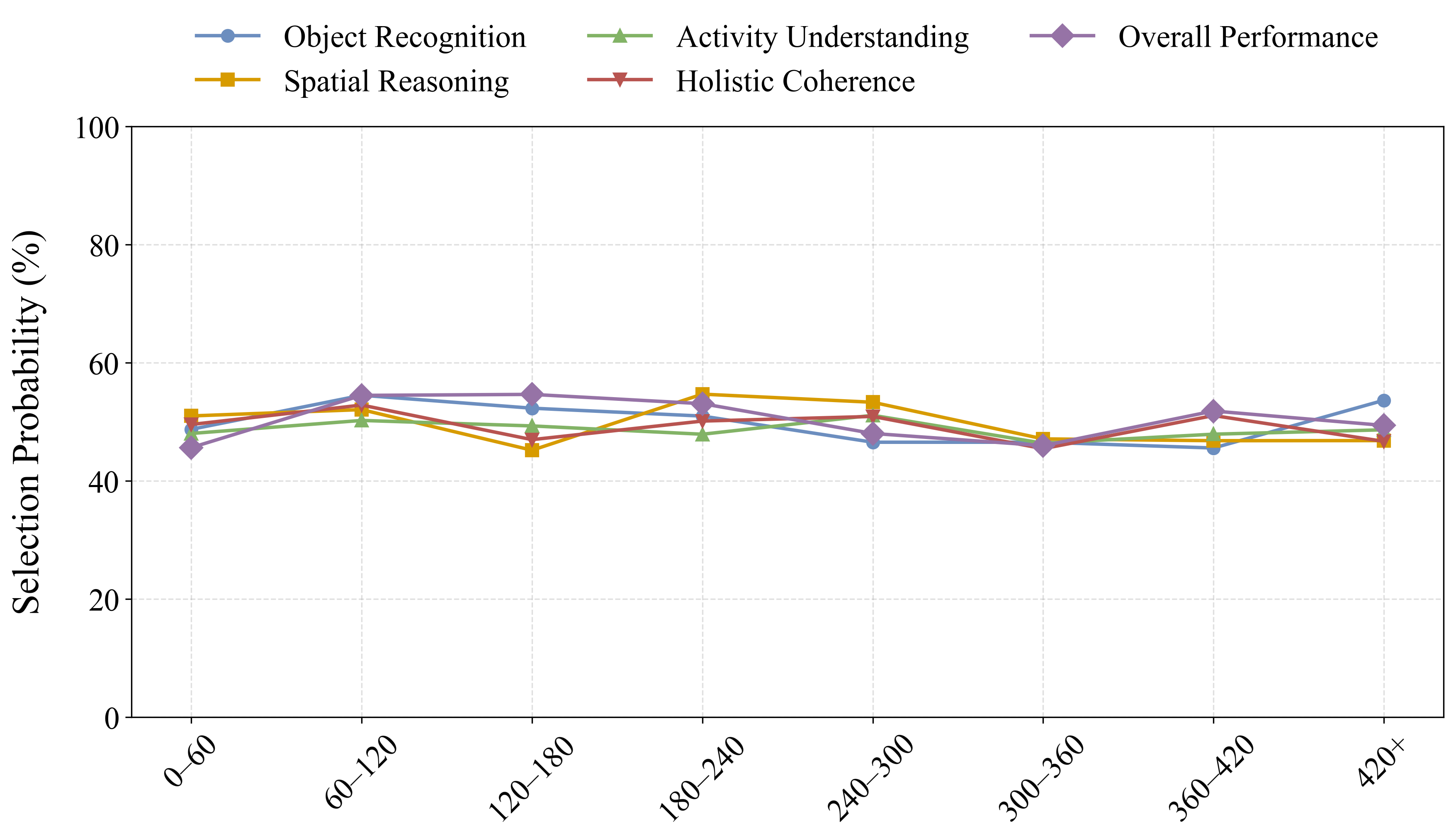}
\\
\vspace{0.2cm}
(b) Length bias.

\caption{Bias analysis of MLLM-based pairwise evaluation: (a) positional bias under response-order reversal and (b) length bias across different response-length differences.}
\label{fig:bias_analysis}
\end{figure}

The robustness of the benchmark is assessed by examining two common sources of evaluation bias: positional bias and length bias. Positional bias refers to a systematic preference for responses presented in a particular order. To examine this effect, each pairwise comparison is conducted twice, with the two candidate descriptions presented in their original and reversed orders. As shown in Fig.~\ref{fig:bias_analysis}(a), positional bias is analyzed separately across the four evaluation dimensions, including object recognition, spatial reasoning, activity understanding, and holistic coherence, as well as for the aggregated evaluation outcome. Across all dimensions and in the overall analysis, more than 85\% of the comparison outcomes remain unchanged after the response order is reversed. The proportions of comparisons favoring the first or second response positions remain consistently low and well balanced. These results indicate that the judge model produces stable decisions across the semantic dimensions and that the proposed evaluation framework is robust to positional bias.

Length bias refers to a tendency to favor longer responses regardless of their semantic quality. For each pairwise comparison, we calculate the difference in response length and analyze the corresponding selection probability across predefined length-difference intervals. As shown in Fig.~\ref{fig:bias_analysis}(b), the analysis is conducted separately for each evaluation dimension and for the aggregated outcome. The selection probability remains centered around 0.5 and is confined to a narrow range of approximately 0.45-0.55 across all length-difference intervals. No monotonic trend favoring either longer or shorter responses is observed. These results indicate that the judge model's preferences are primarily determined by semantic relevance and correctness rather than response verbosity.

\subsubsection{Cloud Cognition End-to-End Latency Evaluation}

To assess the deployment feasibility of cloud-side scene understanding, we measure the user-perceived end-to-end latency of the cloud cognition pipeline under the six representative network profiles defined in Table~\ref{network_conditions}. The measurement begins when a user submits a scene understanding request and ends when the complete textual description is rendered on the user's device. The end-to-end cognition latency is formulated as
\begin{equation}
\label{eq:cloud_cognition_e2e}
T_{\mathrm{cog}}^{\mathrm{E2E}}
=
T_{\mathrm{up}}
+
T_{\mathrm{pre}}
+
T_{\mathrm{inf}}
+
T_{\mathrm{down}},
\end{equation}
where $T_{\mathrm{up}}$ denotes the complete request-to-cloud latency, $T_{\mathrm{pre}}$ represents the cloud-side multimodal preprocessing latency, $T_{\mathrm{inf}}$ denotes the MLLM inference latency, and $T_{\mathrm{down}}$ represents the cloud-to-user response-delivery latency. More specifically, the request-to-cloud latency is further decomposed as
\begin{equation}
\label{eq:request_to_cloud}
T_{\mathrm{up}}
=
T_{\mathrm{req}}
+
T_{\mathrm{ctrl}}
+
T_{\mathrm{frame}},
\end{equation}
where $T_{\mathrm{req}}$ denotes the time required to transmit the user request to the AI agent controller. The controller processing latency $T_{\mathrm{ctrl}}$ includes the time required by the LLM-based controller to interpret the request, infer the user intent, select the scene understanding agent, and generate the corresponding execution plan. The frame-delivery latency $T_{\mathrm{frame}}$ includes the compression and transmission of the current scene frame to the cloud-side agent. The preprocessing latency $T_{\mathrm{pre}}$ covers image decoding, resizing, normalization, and multimodal input construction, whereas $T_{\mathrm{inf}}$ includes visual feature extraction and textual response generation. Finally, $T_{\mathrm{down}}$ is measured from the completion of cloud-side inference until the textual description is rendered on the user interface. It includes response packaging, controller forwarding, network transmission, and interface rendering.

LLaVA-v1.5-13B is used as the cloud-side MLLM for scene understanding under all network conditions. All other model and system configurations are held constant across S1-S6 to ensure a controlled comparison. A total of 100 scene understanding requests are issued under each network profile. The mean end-to-end latency and the 95th-percentile latency are then calculated from the resulting user-perceived latency samples.

\begin{table}[t]
\centering
\caption{User-perceived end-to-end latency breakdown of cloud cognition under different network scenarios. All values are reported in seconds.}
\label{tab:cloud_cognition_latency}
\resizebox{\columnwidth}{!}{%
\begin{tabular}{c cccc cc}
\toprule
Scenario
& $T_{\mathrm{up}}$
& $T_{\mathrm{pre}}$
& $T_{\mathrm{inf}}$
& $T_{\mathrm{down}}$
& E2E Mean
& E2E P95 \\
\midrule
S1 & 0.69 & 0.11 & 2.19 & 0.13 & 3.12 & 3.39 \\
S2 & 0.82 & 0.11 & 2.20 & 0.15 & 3.28 & 3.72 \\
S3 & 1.04 & 0.11 & 2.21 & 0.17 & 3.53 & 4.17 \\
S4 & 0.63 & 0.10 & 2.18 & 0.12 & 3.03 & 3.30 \\
S5 & 1.45 & 0.11 & 2.22 & 0.19 & 3.97 & 5.06 \\
S6 & 1.13 & 0.11 & 2.21 & 0.17 & 3.62 & 4.29 \\
\bottomrule
\end{tabular}%
}
\end{table}

As shown in Table~\ref{tab:cloud_cognition_latency}, the user-perceived cognition latency varies with the underlying network conditions. S4 achieves the lowest mean latency of 3.03~s because of its high bandwidth, low propagation delay, and negligible packet loss, followed by S1 with a mean latency of 3.12~s. The mean latency increases to 3.28~s under S2 and 3.53~s under S3, primarily because reduced bandwidth and increased network instability prolong the transmission of user requests and scene frames, while the preprocessing and MLLM inference times remain relatively stable. S5 exhibits the highest mean and 95th-percentile latencies, reaching 3.97~s and 5.06~s, respectively, because of bandwidth degradation, queue buildup, packet loss, and retransmission overhead. Under S6, the mean latency decreases to 3.62~s as the network gradually recovers. However, its tail latency remains higher than those observed under stable network conditions because some requests are processed during the early stage of network recovery. Overall, MLLM inference constitutes the dominant latency component, whereas request-to-cloud processing and response delivery contribute more substantially under degraded and congested network conditions.

The measured latency further clarifies the functional role of cloud cognition in the proposed architecture. The cloud-side scene understanding agent is designed to support on-demand semantic assistance and high-level contextual reasoning rather than continuous frame-level interaction control. It is therefore excluded from both the MTP loop and the real-time bitrate adaptation loop. Latency-sensitive resource adaptation is performed at the edge and operates on a substantially shorter decision cycle. Consequently, the measured latency indicates that cloud cognition is suitable for asynchronous and on-demand semantic services, but cloud-side inference should not be placed directly within millisecond-level interaction-control paths.

\subsection{Closed-Loop Edge-Cloud Synergy}

We conduct a controlled congestion experiment under S5 to validate the synergy between edge-side bandwidth adaptation and cloud-side scene understanding. In this experiment, the total shared bottleneck bandwidth is progressively reduced from 100~Mbps to 30~Mbps in steps of 10~Mbps, resulting in eight bandwidth levels: 100, 90, 80, 70, 60, 50, 40, and 30~Mbps. Multiple users interact with the virtual environment concurrently under two streaming strategies: the proposed MAPPO-based adaptation method and GCC, which serves as a representative real-time streaming baseline. For each streaming strategy and bandwidth condition, all representative MLLMs generate scene-level descriptions based on the decoded frames received by users. The generated descriptions are then evaluated using the same pairwise MLLM-as-a-judge protocol and metaverse-specific semantic criteria introduced in Subsection B.

\begin{figure}[htbp]
    \centering
    \includegraphics[width=0.48\textwidth]{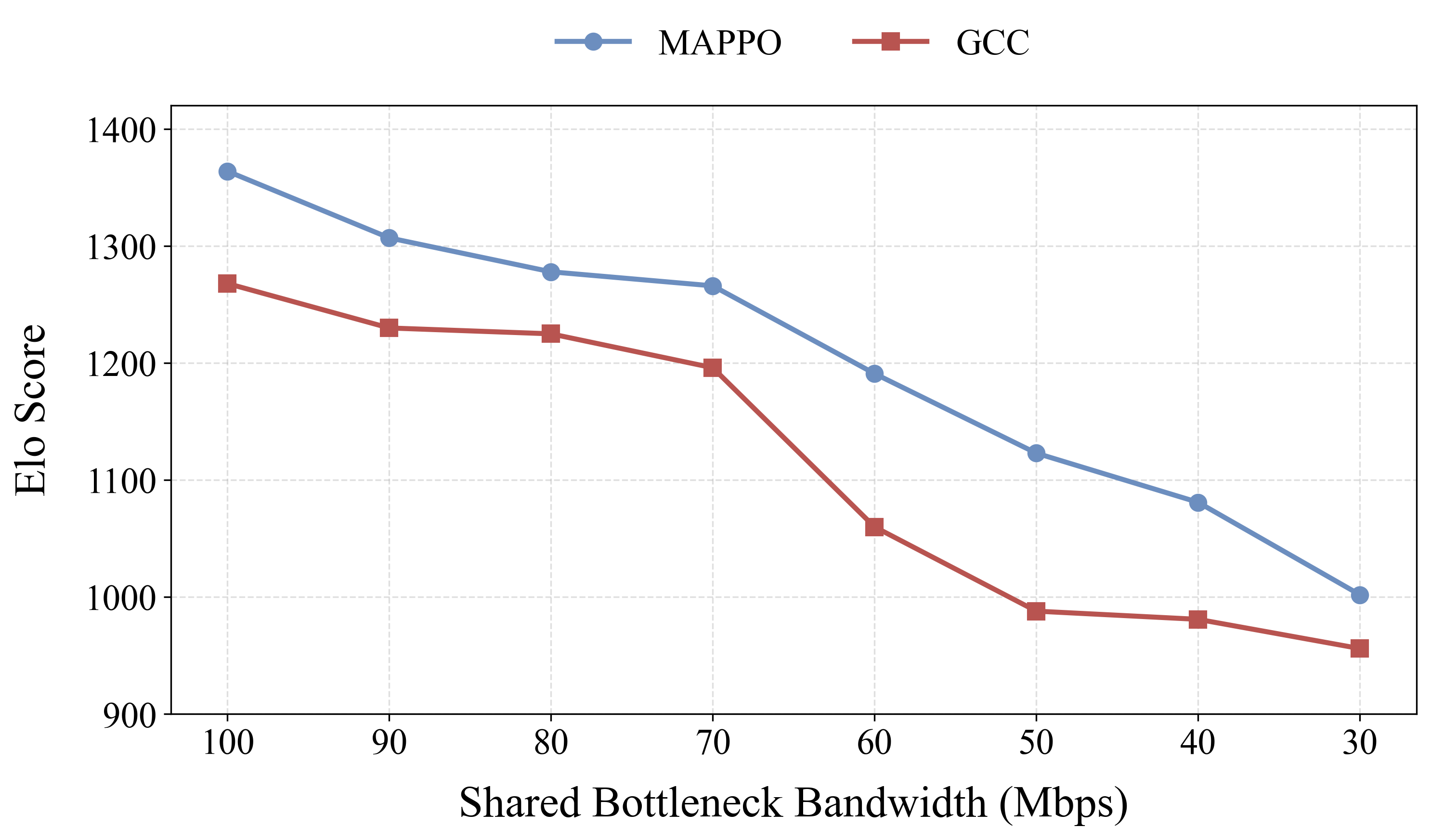}
    \caption{Elo ratings of Gemini-2.5-Pro under MAPPO and GCC in the controlled S5 bandwidth degradation experiment, in which the shared bottleneck bandwidth is reduced from 100~Mbps to 30~Mbps.}
    \label{fig:elo_shift}
\end{figure}

To ensure a consistent and comparable Elo-based evaluation, all representative MLLMs are included in the rating pool. In Fig.~\ref{fig:elo_shift}, we present the Elo trajectory of Gemini-2.5-Pro as a representative case because it achieves the strongest overall performance in the original metaverse scene understanding benchmark. As the shared bottleneck bandwidth decreases from 100~Mbps to 30~Mbps, the Elo rating of Gemini-2.5-Pro gradually declines under both MAPPO and GCC. This result indicates that network congestion degrades the semantic quality of the visual information available to cloud-side MLLM agents.

Compared with GCC, MAPPO consistently maintains higher Elo ratings across all bandwidth levels. Specifically, the Elo rating under MAPPO decreases from 1364 to 1002, whereas that under GCC decreases from 1268 to 956 as the shared bandwidth is reduced from 100~Mbps to 30~Mbps. The performance gap is particularly evident under severe congestion, with MAPPO outperforming GCC by 131, 135, and 100 Elo points at 60, 50, and 40~Mbps, respectively. Although both methods experience substantial performance degradation under the most constrained bandwidth condition, MAPPO still maintains a higher Elo rating than GCC at 30~Mbps. These results demonstrate that the proposed MAPPO-based edge adaptation more effectively preserves the semantic fidelity of user-side visual inputs and consequently improves the reliability of cloud-side scene interpretation under network degradation. The experiment therefore demonstrates measurable cross-layer coupling between edge execution and cloud cognition.

\subsection{Controller Ablation Study}

We conduct an ablation study involving three controller designs: no controller, a rule-based controller, and the proposed AI agent controller. In the no-controller baseline, every user utterance activates both the QoE agent and the scene understanding agent, regardless of the underlying user intent. The rule-based controller activates agents according to predefined keyword-matching rules. Specifically, QoE-related keywords and phrases, such as ``blurred,'' ``lag,'' ``stutter,'' ``low FPS,'' and ``not smooth'' activate the QoE agent, whereas scene-related expressions such as ``describe,'' ``what is happening,'' ``scene,'' ``object,'' and ``where'' activate the scene understanding agent.

In contrast, the proposed AI agent controller performs both intent-aware and state-aware orchestration. Based on the user request, current viewport, network statistics, and edge and cloud workloads, it determines whether to activate the QoE agent, the scene understanding agent, both agents, or neither agent. The controller subsequently generates a structured execution plan specifying the selected agents, their execution order, and the required input data. Under network congestion, the controller prioritizes latency-sensitive QoE adaptation at the edge while invoking the cloud-side scene understanding agent only when semantic feedback is required.

All three controller variants are evaluated using the same cloud-side MLLM, LLaVA-v1.5-13B, the same S5 network trace, and an identical sequence of user utterances. The sequence includes QoE-related requests, scene understanding requests, joint requests, and irrelevant conversational utterances. The average QoE is calculated over the complete evaluation trace, whereas the user-perceived end-to-end cognition latency is averaged over requests that require scene understanding. Consistent with Eq.~\eqref{eq:cloud_cognition_e2e}, the end-to-end latency is measured from the time a user submits a scene understanding request until the complete textual description is rendered on the user's device. The normalized cloud cost quantifies the cloud-side computational resources consumed by MLLM invocations over the complete request sequence, with the no-controller baseline normalized to 1.00.

\begin{table}[t]
\centering
\caption{Controller ablation results under the S5 congestion scenario.}
\label{tab:controller_ablation}
\resizebox{\columnwidth}{!}{%
\begin{tabular}{lccc}
\toprule
Controller Design & QoE & E2E Latency (s) & Cloud Cost \\
\midrule
No controller          & 0.68 & 5.18 & 1.00 \\
Rule-based controller  & 0.78 & 4.38 & 0.68 \\
Proposed AI controller & 0.86 & 3.97 & 0.56 \\
\bottomrule
\end{tabular}%
}
\end{table}

As shown in Table~\ref{tab:controller_ablation}, the no-controller baseline exhibits the weakest overall performance because every utterance triggers both agents, resulting in unnecessary task execution, redundant computation, and increased processing and queueing overhead. The rule-based controller reduces latency and cloud cost through keyword-based filtering but remains limited by fixed rules and a lack of awareness of runtime system conditions. The proposed AI agent controller achieves the highest QoE of 0.86, the lowest end-to-end cognition latency of 3.97~s, and the lowest normalized cloud cost of 0.56. Compared with the rule-based controller, it reduces cognition latency by approximately 9.4\% and cloud cost by approximately 17.6\%. These results demonstrate that intent-aware and state-aware orchestration enables the proposed controller to balance immersive QoE, semantic response latency, and cloud-side resource consumption more effectively.

\subsection{Extension to the Industrial Metaverse}

To further evaluate the versatility of the proposed framework, we extend the case study to an industrial metaverse scenario towards Industry 5.0 \cite{guo2024industrial}. A virtual manufacturing workshop is developed in Unreal Engine with robotic arms, conveyor systems, machine tools, workpieces, and human operators. The experimental platform, streaming pipeline, network profiles, and resource allocation methods remain consistent with those in Section~\ref{case_A}. The results exhibit trends similar to those observed in the virtual city park. Across the six network scenarios, MAPPO achieves an average QoE of 0.86, compared with 0.78 for IPPO and 0.74 for SAC, corresponding to improvements of 10.3\% and 16.2\%, respectively. Under the S5 congestion scenario, MAPPO maintains a QoE of 0.82, while IPPO and GCC achieve 0.70 and 0.51, respectively. These results demonstrate that the proposed resource allocation approach remains effective in a structurally more complex industrial environment.

We also extend the MLLM benchmark to industrial scene understanding by adapting the original semantic criteria to manufacturing tasks \cite{leng2026review}. Specifically, object recognition focuses on equipment, tools, workpieces, and other functionally relevant components; spatial reasoning considers both geometric and functional relationships among industrial entities; activity understanding is extended to operational-state interpretation, including machine operations and human-robot interactions; and holistic coherence evaluates whether these observations are integrated into a consistent interpretation of the manufacturing process and overall operational context. Using the same 400-frame sampling strategy, MLLM set, and pairwise evaluation protocol, Gemini-2.5-Pro achieves the highest performance with a win rate of 0.88 and an Elo rating of 1406, followed by GPT-5-mini with 0.85 and 1370. The ranking is highly consistent with that of the original benchmark, with a Spearman correlation of $\rho=0.91$. These results indicate that the proposed evaluation framework can be effectively adapted to domain-specific industrial semantics.

\subsection{Future Directions}

The present study can be further improved along several directions. First, the MADRL-based bandwidth allocation framework can be extended in terms of both interpretability and application scope. Although the CTDE paradigm enables coordinated policy learning and low-latency decentralized execution, the learned policies provide limited transparency into individual bitrate adaptation decisions. Ante-hoc interpretability could therefore be incorporated by introducing interpretable intermediate factors, such as network congestion, QoE imbalance, and transmission instability, into the actor and critic networks \cite{zhou2026towards}. These representations could improve the transparency of bitrate decisions while preserving efficient decentralized execution. Beyond immersive streaming, the proposed MADRL framework could also be adapted to digital twin systems by incorporating synchronization latency, state-update freshness, and heterogeneous data priorities into the observation and reward formulations \cite{leng2021digital}. In remote semi-physical commissioning, such an adaptive communication policy could dynamically coordinate bandwidth allocation between physical devices and their virtual counterparts. This could help maintain timely and reliable physical-virtual synchronization under time-varying network conditions.

The proposed architecture also provides a foundation for expanding cloud-side agents beyond scene understanding to support generative and procedural content creation. Rather than solely interpreting existing environments, MLLM-based agents could evolve into interactive co-creation assistants. Following human-in-the-loop agentic design workflows~\cite{zheng2025towards}, users could specify high-level objectives, such as modifying a virtual environment or creating a 3D asset. The controller could decompose these objectives into planning, geometry generation, asset selection, and validation subtasks, which could then be assigned to specialized agents across the cloud and edge layers. Intermediate outputs could be returned to users for correction, refinement, or approval before being integrated into the virtual environment.

Scalability and resilience remain important challenges for the AI agent controller. In this work, centralized orchestration is adopted to demonstrate task decomposition, agent selection, and cross-layer coordination. However, as the number of users, agents, and concurrent tasks increases, a single controller may become a computational and communication bottleneck. A promising direction is to combine hierarchical orchestration with self-organizing mechanisms \cite{leng2025high}. Multiple edge-side and cloud-side controllers could be organized hierarchically to manage concurrent tasks across different virtual regions, user groups, or agent categories. Lower-level controllers could handle latency-sensitive scheduling and resource allocation based on local system states, while the central controller maintains global objectives and manages inter-group dependencies. Agents could further form temporary collaboration groups based on task dependencies, resource availability, and deployment locality, allowing workloads to be redistributed when individual nodes become overloaded or unavailable.

Another future direction concerns the evolution of the AI agent controller toward more human-centric and resilient orchestration, in line with manufacturing system design principles for Industry 5.0 \cite{leng2026manufacturing}. Future controllers could incorporate human preferences, operational roles, and interaction feedback into task planning and agent coordination, rather than focusing solely on system-level performance objectives. Human intervention could also be preserved for safety-critical or high-impact decisions. To enhance resilience, the controller could dynamically reconfigure agent assignments and edge-cloud execution paths under workload fluctuations, agent failures, or infrastructure disruptions. These capabilities could improve operational continuity and support adaptive and efficient system performance.

\section{Conclusion}
\label{conclusion}

This paper investigates how agentic AI can be systematically integrated into metaverse systems to address the limitations of existing platforms in intelligence, adaptability, and real-time responsiveness. We propose a unified thing-edge-cloud architecture that organizes heterogeneous agents according to their computational characteristics and temporal requirements, enabling coherent perception, reasoning, and action across system layers. Within this framework, we design an AI agent controller that performs intent understanding, task decomposition, cross-layer assignment, and performance-aware replanning, thereby serving as the central orchestration mechanism for agentic behavior. To support time-critical interaction, we further develop an edge-based MADRL approach for dynamic bandwidth allocation, demonstrating how lightweight agents can collaboratively adapt to fluctuating network conditions and improve user QoE. In addition, we construct a metaverse-specific scene understanding dataset using a representative Unreal Engine environment and introduce an MLLM-as-a-judge evaluation paradigm with semantic criteria tailored to metaverse perception. Together, these contributions provide a unified framework for integrating low-latency edge execution with high-level cloud cognition in intelligent and adaptive metaverse systems.

\appendices

\bibliographystyle{IEEEtran}
\bibliography{refs}

\vspace{-5 mm}

\begin{IEEEbiography}[{\includegraphics[width=1in,height=1.25in,clip,keepaspectratio]{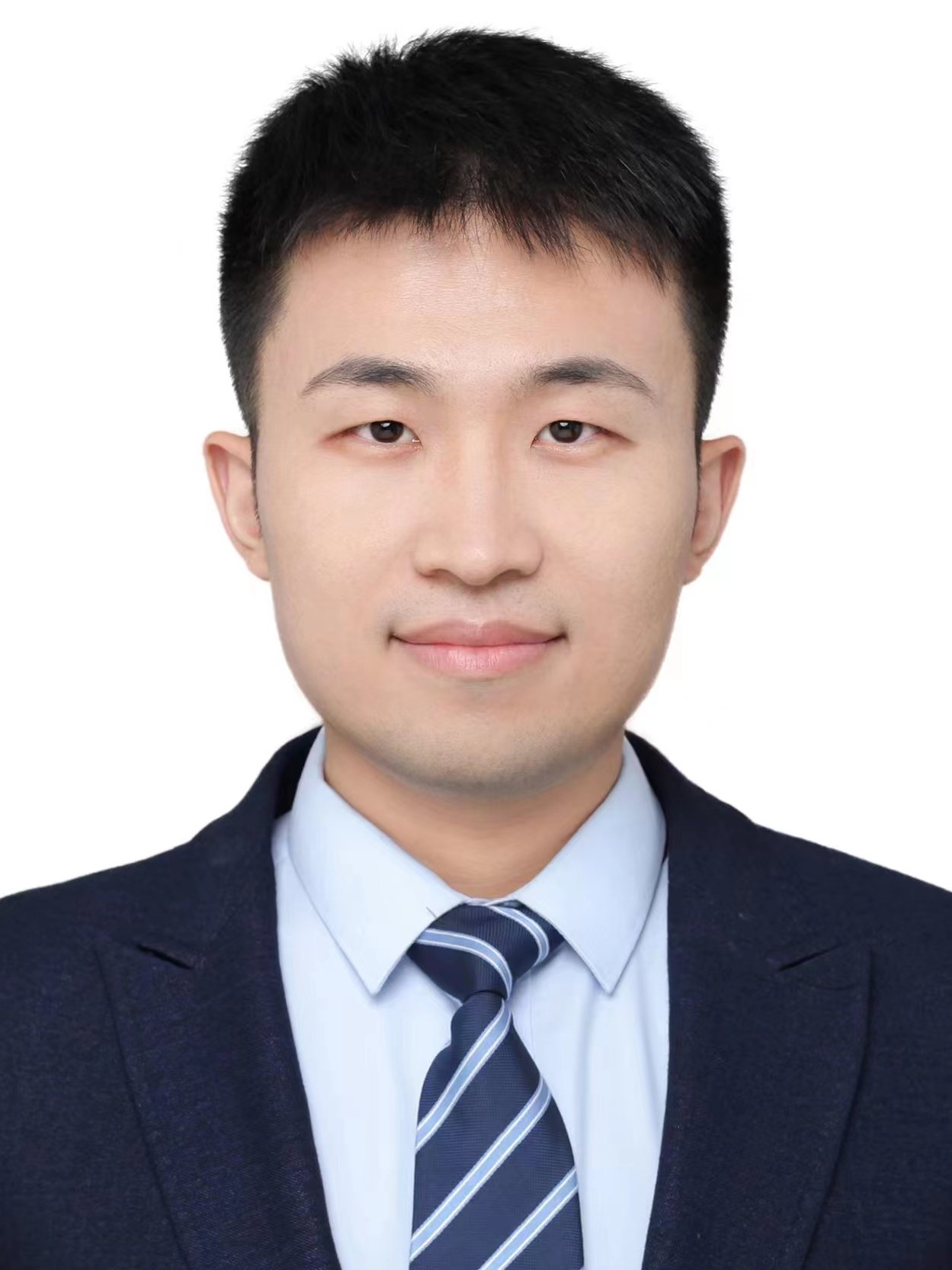}}]{Zijian Long}
(zlong038@uottawa.ca) received the B.Sc. degree in Software Engineering from Beijing Institute of Technology, China, in 2016 and the M.Sc. degree in Electrical and Computer Engineering from the University of Ottawa, Canada, in 2020. He is currently a Ph.D. candidate in the School of Electrical Engineering and Computer Science, University of Ottawa. His research interests include metaverse, XR network, and reinforcement learning.
\end{IEEEbiography}

\begin{IEEEbiography}[{\includegraphics[width=1in,height=1.25in,clip,keepaspectratio]{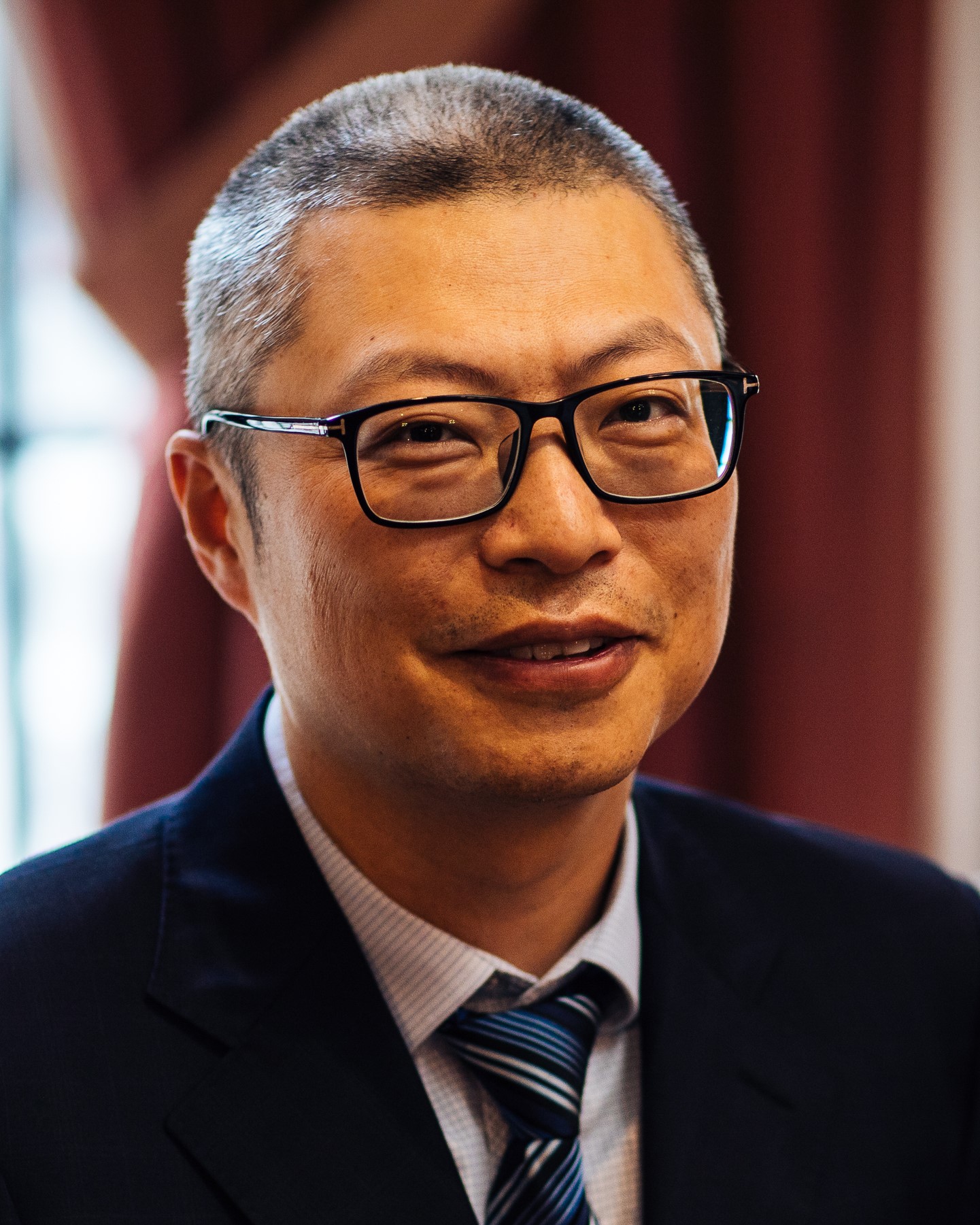}}]{Haiwei Dong}
(haiwei.dong@ieee.org) is an Adjunct Professor at the University of Ottawa, and the Chief Technology Officer of Dayan Technologies Co., Ltd. Previously, he was a Principal Researcher and Director at Huawei Canada, a Research Scientist at the University of Ottawa, a Postdoctoral Fellow at New York University, a Research Associate at the University of Toronto, and a Postdoctoral Research Fellow of the Japan Society for the Promotion of Science (JSPS). He received the Ph.D. degree from Kobe University in 2010 and the M.Eng. degree from Shanghai Jiao Tong University in 2008. He currently serves as an Associate Editor-in-Chief of \textsc{IEEE Multimedia}, a Senior Associate Editor of \textsc{IEEE Consumer Electronics Magazine}, an Associate Editor of \textsc{IEEE Transactions on Consumer Electronics}, and an Associate Editor of \textsc{ACM Transactions on Multimedia Computing, Communications and Applications}. He is a Senior Member of IEEE and ACM, and a registered Professional Engineer in Ontario, Canada. His research interests include physical AI, multimedia, the metaverse, digital twins, and robotics.
\end{IEEEbiography}

\vspace{-120 mm}

\begin{IEEEbiography}[{\includegraphics[width=1in,height=1.25in,clip,keepaspectratio]{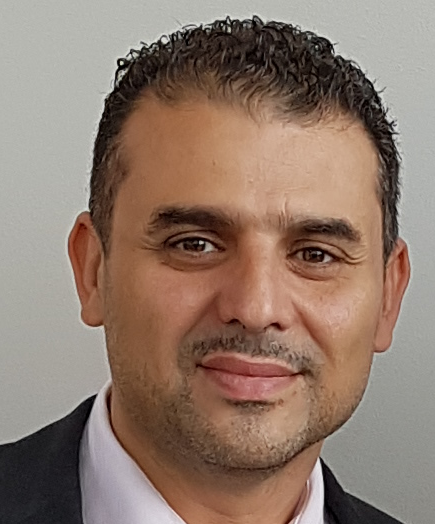}}]{Abdulmotaleb El Saddik}
(elsaddik@uottawa.ca) is an award-winning technologist, Distinguished Professor, and visionary leader in Embodied AI, Digital Twins, and Mixed Reality. He has supervised more than 170 graduate students and is the author of 10 books, over 600 scholarly articles, and 6 patents. His work bridges innovation, mentorship, and human impact. He is a Fellow of the Royal Society of Canada, IEEE, the Canadian Academy of Engineering, and the Engineering Institute of Canada. His honors include the Friedrich Wilhelm Bessel Award, the IEEE Instrumentation \& Measurement Technical Achievement Award, and the prestigious IEEE A.G.L. McNaughton Gold Medal.
\end{IEEEbiography}

\end{document}